\documentclass[11pt]{article}

\usepackage[utf8]{inputenc}
\usepackage[T1]{fontenc}
\usepackage{lmodern}
\usepackage[margin=1in]{geometry}
\usepackage{setspace}
\usepackage{amsmath,amssymb}
\usepackage{booktabs}
\usepackage{graphicx}
\usepackage[round,authoryear]{natbib}
\usepackage{xcolor}
\usepackage[hidelinks]{hyperref}
\usepackage{xurl}
\hypersetup{pdftitle={Drifting apart: Suomi NPP and NOAA-20 nighttime lights across the satellite switch},
  pdfauthor={Serik Iskakov}}

\title{Drifting apart: Suomi NPP and NOAA-20 nighttime lights across the
satellite switch}
\author{Serik Iskakov\\
Center for Strategic Research, Astana, Kazakhstan\\
\href{mailto:iskakovs@csr.kz}{iskakovs@csr.kz} \quad ORCID \href{https://orcid.org/0009-0003-8013-5377}{0009-0003-8013-5377}}
\date{\today}

\begin{document}
\maketitle

\begin{abstract}
\noindent Satellite images of nighttime lights are widely used to measure
regional economic activity. NASA's Black Marble products, the main source of
calibrated nighttime lights since 2012, were built from the VIIRS instrument on
the Suomi NPP satellite, whose data delivery ended in November 2026; the series
now continues from NOAA-20. I compare the two satellites' annual composites
over 2018--2025, the years both observed, in 185 first-level regions of six
countries that differ in latitude, climate, gas flaring and lighting:
Kazakhstan, Uzbekistan, Italy, Egypt, Vietnam and Kenya. The two series drift
apart in all of them. Outside gas flares, the ratio of NOAA-20 to Suomi NPP
light fell by 7 to 17\% between 2018--2020 and 2023--2025 and by 1.6 to 5.1\%
a year within regions, and NOAA-20 reads less than Suomi NPP in 183 of the 185
regions. The drift appears from the equator to $55^\circ$\,N, with and without
snow. Pixels lit in 2018 drift by 6 to 10\%, most where lights are dim, and
NOAA-20 records far less of the faint light that later appears in pixels dark
in 2018, which adds 1 to 8 points. Against an independent product built from
Suomi NPP's own observations, Black Marble's Suomi NPP series grows faster in
lit pixels in all six countries while its NOAA-20 series stays closer, so much
of the drift appears to arise in how the Suomi NPP series is produced.
In Kazakhstan, studied in detail, the gap is widest in dimly lit districts,
and monthly ratios do not repeat between years. A hierarchical calibration
model gives correction factors with uncertainty. In a placebo switch, a naive
change of satellite turns growth in lights of 12 log points into a fall of 2,
while lights--GDP elasticities estimated with year effects barely move. I give practical recommendations,
including on which satellite a spliced series should follow, and release the
processing code as the open-source R package \texttt{ntlpanel}.

\end{abstract}

\section{Introduction}\label{sec:intro}

Nighttime lights observed from space have become a standard proxy for
economic activity where official statistics are scarce, late or available only
for large areas \citep{henderson2012, donaldson2016}. Since 2012 the Visible
Infrared Imaging Radiometer Suite (VIIRS) has provided nighttime radiance at a
resolution of about 500\,m, and NASA's Black Marble products turn its raw
observations into daily, monthly and annual composites corrected for moonlight,
atmosphere and snow \citep{roman2018}. Researchers sum these composites over
administrative regions or grid cells to build panels, and then use the panels
in growth regressions, difference-in-differences designs and event studies
\citep{gibson2021which}.

For most of its history the Black Marble series came from a single instrument,
on the Suomi NPP satellite. NOAA stopped delivering Suomi NPP data to users on
2 November 2026 and scheduled the satellite's descent for reentry from
December \citep{nesdis2026}. The series continues from the VIIRS instrument on
NOAA-20, which has produced a parallel Black Marble series since 2018. Any
panel that extends past 2026 therefore crosses from one sensor to the other.
An instrument-level comparison finds the two Day/Night Bands consistent, with
NOAA-20 reading about 5\% lower \citep{cao2019}, and work on Black Marble
uncertainty attributes most retrieval error to viewing angle and atmosphere
\citep{wang2021}. Applied
researchers, however, do not use single observations: they use processed
composites summed over regions. Whether the two sensors agree at that level,
how much any gap varies across places and seasons, and what it does to the
estimates that economists report has not, to my knowledge, been documented.

This paper answers those questions for six countries. I compare annual Black
Marble composites from the two satellites over 2018--2025, when both observed
the same places, region by region and with identical processing, in
Kazakhstan, Uzbekistan, Italy, Egypt, Vietnam and Kenya. The countries span the
equator to $55^\circ$\,N and include snowy steppe, desert, a tropical delta and
the Alps, heavy gas flaring and none, and cities with and without LED street
lighting. In all six the two series drift apart. Summed over each country's
regions and outside gas flares, NOAA-20 read 3 to 7\% less than Suomi NPP in
2018--2020 and 11 to 21\% less in 2023--2025, and the ratio fell in 183 of the
185 regions. The drift is not confined to one kind of pixel: lit areas drift by
6 to 10\%, most where lights are dim, and NOAA-20 records far less of the faint
light that appears in pixels that were dark in 2018. An independent product
built from Suomi NPP's own observations grows more slowly than Black Marble's
Suomi NPP series in the lit pixels of every country and stays closer to its
NOAA-20 series, so much of the drift appears to arise in how the Suomi NPP
series is produced rather than in the lights or the sensors.

Kazakhstan, where I also have districts, monthly composites and regional
accounts, serves as a detailed case. There the gap is widest and drifts fastest
in dimly lit districts, so regional factors cannot be carried to smaller units,
and a factor estimated from all overlap years under-corrects the years nearest
the switch. Monthly data are less reliable still: at high latitude the
snow-free composites lose the winter to snow and most of the summer to short
nights, and the ratio between the satellites in the months that remain is
unstable within a year and does not repeat between years.

The paper makes four contributions. First, I document the size, heterogeneity and
drift of the gap between the two satellites at the level of aggregation used in
applied work, in six countries, and show that snow, latitude, gas flares and
the kind of lighting do not explain it. Second, I locate where the drift
arises: in lit pixels and in formerly dark ones, and, by comparison with an
independent product, mainly in the Suomi NPP series. Third, for Kazakhstan, I
propose a hierarchical model for the log ratio between the satellites, with
region, calendar-month and year effects, that yields correction factors with
uncertainty, and I show how that uncertainty and a naive switch affect two
typical analyses, an event study and a lights--GDP regression. Fourth, I turn
these results into practical recommendations, including on which satellite a spliced
series should follow, and release the processing code as the open-source R
package \texttt{ntlpanel} \citep{ntlpanel}.

Section~\ref{sec:background} describes the products and what is known about
the two sensors. Section~\ref{sec:data} sets out the data and methods.
Section~\ref{sec:xc} presents the drift across the six countries and
Section~\ref{sec:kz} the detailed case of Kazakhstan. Section~\ref{sec:robust}
reports robustness checks and Section~\ref{sec:guidance} recommendations for
users. Section~\ref{sec:concl} concludes.

\section{Background}\label{sec:background}

\subsection{Black Marble products}

The VIIRS Day/Night Band measures low-light radiance at night. NASA's Black
Marble suite \citep{roman2018} processes these measurements into products,
first for Suomi NPP (prefix VNP46) and later also for NOAA-20 (prefix VJ146). I
use Collection~2 of the monthly (VNP46A3, VJ146A3) and annual (VNP46A4,
VJ146A4) composites, distributed in $10^\circ \times 10^\circ$ tiles on a
15 arc-second grid. Each composite comes in near-nadir and all-angle versions,
for snow-free and snow-covered conditions, together with the number of
observations behind each pixel and a quality flag that separates good
retrievals from poor and gap-filled ones.

\subsection{Why the two sensors can differ}

Differences between the two series can arise at several stages: the sensors'
calibration and spectral response, the time and geometry of observation, and
the processing that selects and combines observations into composites.
\citet{cao2019} compare the two Day/Night Bands over tropical deep convective
clouds lit by reflected moonlight; they find NOAA-20 lower by up to about 5\%
and conclude that the two instruments are consistent. \citet{wang2021}
quantify uncertainty in Black Marble retrievals, find that angular and
atmospheric effects dominate it and that snow misclassified as snow-free can
inflate retrieved radiance sharply, and recommend combining observations from
the two satellites to reduce gaps. A ten-year review of Suomi NPP's Day/Night Band by NASA's VIIRS calibration
support team describes a gradual fall in the response of all its gain stages,
which the on-board calibration tracks, and reports NOAA-20's band as very
stable over its first three years \citep{chen2021}. The bands' spectral
responses differ, however: Suomi NPP's shifted towards shorter wavelengths early
in its mission, NOAA-20's has not changed, and the Collection~2 reprocessing
applies no adjustment between platforms because the spectra of the lamps
observed vary too much \citep{roman2024}. None of these
studies reports the gap in regional sums of the finished composites, which is
the quantity that enters applied work.

\subsection{Sensor changes in applied work}

Economists have faced a sensor change before, when VIIRS replaced the older
DMSP-OLS series. That change, between instruments with different resolution,
saturation and dynamic range, led to harmonised series built by statistical
mapping between the two \citep{li2020} and to comparisons of which series to
use for which question \citep{gibson2021which}. The Suomi NPP to NOAA-20
switch is a smaller change between two copies of the same instrument, and it is
tempting to treat it as negligible. The results below suggest it is not.
NASA has asked users to move to the NOAA-20 and NOAA-21 products ahead of the
end of Suomi NPP deliveries \citep{earthdata2026transition}. Collection~2 adjusts
the Suomi NPP product for the yearly change in its own spectral response
\citep{laadsvj146a2} but applies no adjustment between platforms
\citep{roman2024}. Harmonised nighttime-light series, by contrast, have
addressed the break between DMSP and VIIRS and continue to rely on Suomi NPP
alone after 2012 \citep{li2020, cheng2026}. I am not aware of a published
harmonisation of the Suomi NPP and NOAA-20 Black Marble series.

\section{Data and methods}\label{sec:data}

\subsection{Data}

\paragraph{Products and period.} Annual composites cover 2018--2025, the years
in which both satellites produced annual Black Marble products. For Kazakhstan,
monthly composites cover 2023 and 2024 for seven regions. In the
baseline I use the near-nadir snow-free composite and keep pixels with quality
flags 0 (good, more than three observations) and 1 (poor, three or fewer), and
I treat pixels with no observation in the period as missing rather than dark.
Section~\ref{sec:robust} varies the quality flags kept, the composite and the
minimum number of observations per pixel.

\paragraph{Countries and regions.} I use the first-level administrative units
of six countries as delimited in GADM~4.1, and call them regions: Kazakhstan's
14, which predate its boundary changes of 2018 and 2022; Uzbekistan's 14 (12
regions, the Republic of Karakalpakstan and the city of Tashkent); Italy's 20
regions; Egypt's 27 governorates; Vietnam's 63 provinces; and Kenya's 47
counties, 185 regions in all. The countries were chosen to differ in the
conditions that might drive a gap between the satellites
(Table~\ref{tab:xc}). Kazakhstan, at about $41^\circ$--$55^\circ$\,N, has long
snowy winters and short summer nights; Uzbekistan lies to its south with little
snow; both have large gas flares. Italy spans $36^\circ$--$47^\circ$\,N and
includes Rome, whose street lights were converted to LED in 2017 and over which
NOAA-20 read about 6\% below Suomi NPP in 2019--2022 \citep{roman2024}. Egypt
is desert with clear skies and dense lights along the Nile; Vietnam is
tropical, cloudy and growing fast; Kenya straddles the equator and, outside its
cities, is dimly lit. For Kazakhstan I also use its 174 districts (GADM
level~2) to study heterogeneity, its monthly composites and its regional
accounts. I read the Black Marble tiles that cover each country's land parts
of at least 100\,km$^2$, which leaves out a few small remote islands.

\paragraph{Aggregation.} For each region and period I compute the sum of
radiance over pixels weighted by the share of each pixel inside the region,
together with the share of the region's area that has a valid observation and
the mean number of usable nights per pixel. Annual composites have a valid
observation over at least 96\% of every region in every year, so all
region-years enter the annual comparison. A region-month of Kazakhstan's
monthly data enters the comparison only when both satellites have a valid
observation over at least 95\% of the region and a mean of at least three
usable nights per pixel; I call these region-months usable. All processing
uses the R package \texttt{ntlpanel} \citep{ntlpanel}, so that the two series
pass through identical steps.

\subsection{Measuring the gap}

Let $Y^{\mathrm{NPP}}_{it}$ and $Y^{\mathrm{N20}}_{it}$ be the radiance totals
of region $i$ in period $t$ from the two satellites, and let $\mathcal{T}_i$ be
the periods in which both are valid. The simple correction factor for region
$i$ is the ratio estimator
\begin{equation}\label{eq:ratio}
  \hat b_i = \frac{\sum_{t\in\mathcal{T}_i} Y^{\mathrm{N20}}_{it}}
                  {\sum_{t\in\mathcal{T}_i} Y^{\mathrm{NPP}}_{it}},
  \qquad \text{level shift}_i = 100\,(\hat b_i - 1)\,\%,
\end{equation}
and a Suomi NPP series is put on the NOAA-20 scale by multiplying it by
$\hat b_i$. I also report the coefficient of variation of the
period-by-period ratio $Y^{\mathrm{N20}}_{it}/Y^{\mathrm{NPP}}_{it}$, which
measures how stable the relation is over time, and the correlation between the
two series. Because the ratio may drift, I also compute $\hat b_i$ separately
for 2018--2021 and 2022--2025, and estimate the trend in the log ratio
$r_{it}=\log(Y^{\mathrm{N20}}_{it}/Y^{\mathrm{NPP}}_{it})$ by least squares on the
year, region by region and pooled with region effects, with standard errors
clustered by region. For monthly data the same quantities are computed for each
year from the usable months and compared with the annual factor of the same
year.
Across countries I summarise the drift by the change in the ratio of totals
summed over a country's regions between the means of 2018--2020 and 2023--2025,
and by the pooled within-region trend in $r_{it}$, with standard errors
clustered by region.

\subsection{A hierarchical calibration model}\label{sec:model}

The ratio estimator treats each region, and in monthly data each region-month,
in isolation. With eight annual overlaps per region this is adequate, but in
monthly data many region-months have one or two valid observations or none.
I therefore model the log ratio for region $i$, calendar month $m$ and year
$t$ as
\begin{equation}\label{eq:model}
  r_{imt} = \log\frac{Y^{\mathrm{N20}}_{imt}}{Y^{\mathrm{NPP}}_{imt}}
          = \mu + \alpha_i + \gamma_m + \delta_{im} + \lambda_t + \varepsilon_{imt},
\end{equation}
with $\alpha_i \sim N(0,\sigma_\alpha^2)$,
$\delta_{im} \sim N(0,\sigma_\delta^2)$,
$\lambda_t = \lambda_{t-1} + \eta_t$ with $\eta_t \sim N(0,\sigma_\lambda^2)$, and
$\varepsilon_{imt} \sim N(0,\sigma^2/w_{imt})$. The year effects $\lambda_t$
follow a random walk, which lets the gap drift as it does in
Section~\ref{sec:stability} without imposing a linear trend. The region effects
$\alpha_i$ are partially pooled, so regions with few usable months borrow
strength from the others; the calendar-month effects $\gamma_m$ capture
seasonality common to all regions, and $\delta_{im}$ lets it vary by region.
The weights $w_{imt}$ increase with the valid share of the region and the
number of usable nights per pixel, because thin composites are noisier. For
annual data the month terms drop out and the model reduces to partially pooled
region factors along a common path over years.

The correction factor for region $i$, month $m$ and year $t$ is
$b_{imt} = \exp(\mu + \alpha_i + \gamma_m + \delta_{im} + \lambda_t)$. To
splice a series at the switch I use the factors of the last overlap years;
carrying the random walk beyond them widens the intervals accordingly.

I fit the model in a Bayesian framework \citep{gelmanhill2007}, which gives a
posterior distribution for every $b_{imt}$. The intercept has a $N(0,0.5^2)$
prior and every standard deviation a half-normal prior with scale 0.5; on the
log scale this allows effects of up to about 65\% while ruling out implausibly
large ones. I sample with the No-U-Turn sampler in PyMC \citep{pymc2023}, four
chains of 2000 draws after 3000 tuning steps, and check convergence by $\hat R$
and divergent transitions. A linear mixed model with region random effects and
year fixed effects, fitted by restricted maximum likelihood in
\texttt{statsmodels} \citep{statsmodels2010}, serves as a check. I do not add
a spatial term: with 14 regions it would not be identified separately from the
region effects.

Months lost to snow or short nights are not missing at random: their absence
depends on latitude and season, which may also affect the ratio. Factors for
region-months without data are therefore predictions from the model rather
than estimates, and I flag them as such. I report results with and without
the high-latitude months, and treat the comparison as a sensitivity analysis in
the sense of \citet{littlerubin2019}.

\subsection{Propagating calibration uncertainty}\label{sec:propagation}

A spliced series inherits the uncertainty of its correction factors. I carry
it into downstream estimates by repeating the analysis over $M$ draws of the
factors. For each draw $k=1,\dots,M$ from the posterior of
model~\eqref{eq:model} I splice the series, estimate the quantity of interest
$\hat Q_k$ with its sampling variance $U_k$, and combine the results with
Rubin's rules \citep{rubin1987}:
\begin{equation}\label{eq:rubin}
  \bar Q = \frac{1}{M}\sum_{k=1}^M \hat Q_k, \qquad
  T = \bar U + \Bigl(1+\frac{1}{M}\Bigr) B, \qquad
  \bar U = \frac{1}{M}\sum_{k=1}^M U_k, \quad
  B = \frac{1}{M-1}\sum_{k=1}^M (\hat Q_k - \bar Q)^2 .
\end{equation}
The share of $T$ due to $B$ measures how much calibration uncertainty adds to
the usual sampling uncertainty.

\subsection{Consequences for estimates}\label{sec:consequences}

A uniform shift between sensors is absorbed by period fixed effects, so its
effect depends on the design. Analyses without period effects, such as trends,
growth rates or comparisons with national accounts, are hit by the full shift.
Designs with region and period effects are hit by the part of the shift that
differs between regions, and are biased when that part is correlated with
treatment. I quantify both cases.

\paragraph{Placebo event study.} I set a placebo switch at $t_0=2022$, inside
the overlap, so that the series a single sensor would have given is known:
Suomi NPP throughout. I compare it with three series that use Suomi NPP up to
2021 and NOAA-20 from 2022: a naive series; one that divides NOAA-20 by each
region's ratio estimator~\eqref{eq:ratio} over 2018--2021; and one that divides
it by the region's 2021 factor from model~\eqref{eq:model} fitted to 2018--2021
only, the information a researcher has at the switch. I assign placebo
treatment to the five oil-producing regions (Atyrau, Mangghystau, West
Kazakhstan, Aqt\"obe and Qyzylorda) and, in turn, to every one of the 3432 ways
of choosing 7 of the 14 regions, and estimate
\begin{equation}\label{eq:es}
  \log Y_{it} = a_i + \lambda_t + \sum_{k\neq -1}\beta_k\,
  \mathbf{1}\{t - t_0 = k\}\, D_i + u_{it}.
\end{equation}
with $k$ from $-4$ to 3. The spurious effect of the switch is the difference
between a series' estimates and those from Suomi NPP alone. I summarise the
post-switch coefficients by their mean, $\bar\beta=\frac14\sum_{k=0}^{3}\beta_k$,
with standard errors clustered by region. With 14 clusters the normal
approximation behind clustered standard errors can be poor
\citep[Section~5.1]{roth2023}, so I use critical values from a $t$
distribution with 13 degrees of freedom, and I read the spread of estimates
over all 3432 random assignments as a randomisation distribution. For the
model-based splice I
carry the uncertainty of the factors into $\bar\beta$ with 200 posterior draws
and Rubin's rules~\eqref{eq:rubin}. For designs without year effects I compare
the mean change in log lights from 2021 to 2022.

\paragraph{Lights--GDP benchmark.} In the spirit of \citet{henderson2012} I
relate official gross regional product (GRP) to lights. GRP at current prices
and its volume index come from the Bureau of National Statistics of Kazakhstan
\citep{bns2021gdp, bns2023grp, bns2024grp, bns2025grp, bns2026grp}, for 2018--2020
and 2022--2025; I could not obtain the regional figures for 2021. The cities of
Astana, Almaty and Shymkent and the regions created in 2022 are added to the
GADM region that contains them; the sum over regions equals the published
national GDP in every year. I estimate two specifications. In levels, log GRP
is regressed on log lights with region and year effects (98 region-years). In
growth rates, the real growth of GRP, taken from the volume indices, is
regressed on the change in log lights with year effects (84 region-years:
2019, 2020 and 2022--2025); where a GADM region joins several statistical
units, their volume indices are combined with weights equal to each unit's GRP
divided by its volume index. Each specification is estimated on five series:
Suomi NPP alone, NOAA-20 alone, the naive switch in 2022 and the two spliced
series of the placebo study, with standard errors clustered by region,
$t_{13}$ critical values and, for the model splice, Rubin's rules over 200
posterior draws. A correction that works should restore the elasticity
estimated on Suomi NPP data alone.

\subsection{Gas flares, snow, faint light and an independent product}\label{sec:sources}

\paragraph{Gas flares.} Flare sites come from EOG's VIIRS Nightfire site
records \citep{zhizhin2026flares}. I keep the sites with at least one valid
detection in 2018--2025 within 10\,km of a country and recompute every regional
sum without the pixels within 2 or 5\,km of a site, with buffers drawn in an
equal-area projection centred on the country. Section~\ref{sec:xc} reports all
results outside the 2\,km buffers.

\paragraph{Snow.} Each annual file holds, besides the snow-free composite, a
snow-covered composite, and each counts the nights it uses. For every pixel I
take the share of its nights flagged as snow, and average it over a region or
district weighted by the pixel's snow-free light, since the gap is measured on
lit pixels. I compute it for each satellite, and take the difference between
the two as their disagreement about snow. In Kazakhstan I relate the log ratio
between the satellites to snow exposure and disagreement across regions and,
with region and year effects, within regions over time.

\paragraph{Faint light.} To see where in the range of brightness the drift
arises, I put every pixel of a country in a class by its light in 2018,
averaged over both satellites: unlit (exactly zero in both), then 0--0.1,
0.1--0.5, 0.5--2, 2--10, 10--50 and above 50\,nW\,cm$^{-2}$\,sr$^{-1}$, with
pixels within 2\,km of a flare site in a class of their own. The classes stay
fixed, and for each satellite and year I sum the light in each class and
record the share of its pixels with any light. I call pixels above
0.5\,nW\,cm$^{-2}$\,sr$^{-1}$ in 2018 lit, and the unlit ones formerly dark.
The classes below 0.5 are dominated by pixels where only one satellite recorded
light in 2018, and I do not interpret them. Because the classes are drawn on
2018 values, comparisons that involve a product other than Black Marble start
from 2019--2020.

\paragraph{Independent product.} I compare both Black Marble series with EOG's
annual VIIRS composites \citep{elvidge2017, elvidge2021}. These come from the
same Day/Night Band but are processed independently: they use only nights free
of moonlight and cloud, drop outliers such as fires with a twelve-month median,
and set cells below a background threshold to zero \citep{elvidge2021}. The
files I use are built from Suomi NPP alone for 2018--2021 (version~2.1) and
2023--2025 (a later release), and from both satellites for 2022. EOG's regional
sums include flares, so I compare the products outside flare pixels through
the pixel classes, and region by region only where pixels within 2\,km of a
flare site hold less than 5\% of Suomi NPP's light: 171 of the 185 regions.

\paragraph{Extraction.} I recompute Kazakhstan's Suomi NPP regional sums from
the same files with the World Bank's \texttt{blackmarbler} package
\citep{blackmarbler}. The package reads only the Suomi NPP products,
so this checks the extraction itself rather than the gap.

\section{The drift across six countries}\label{sec:xc}

\subsection{Size and timing}

\begin{figure}[tbp]
\centering
\includegraphics[width=\textwidth]{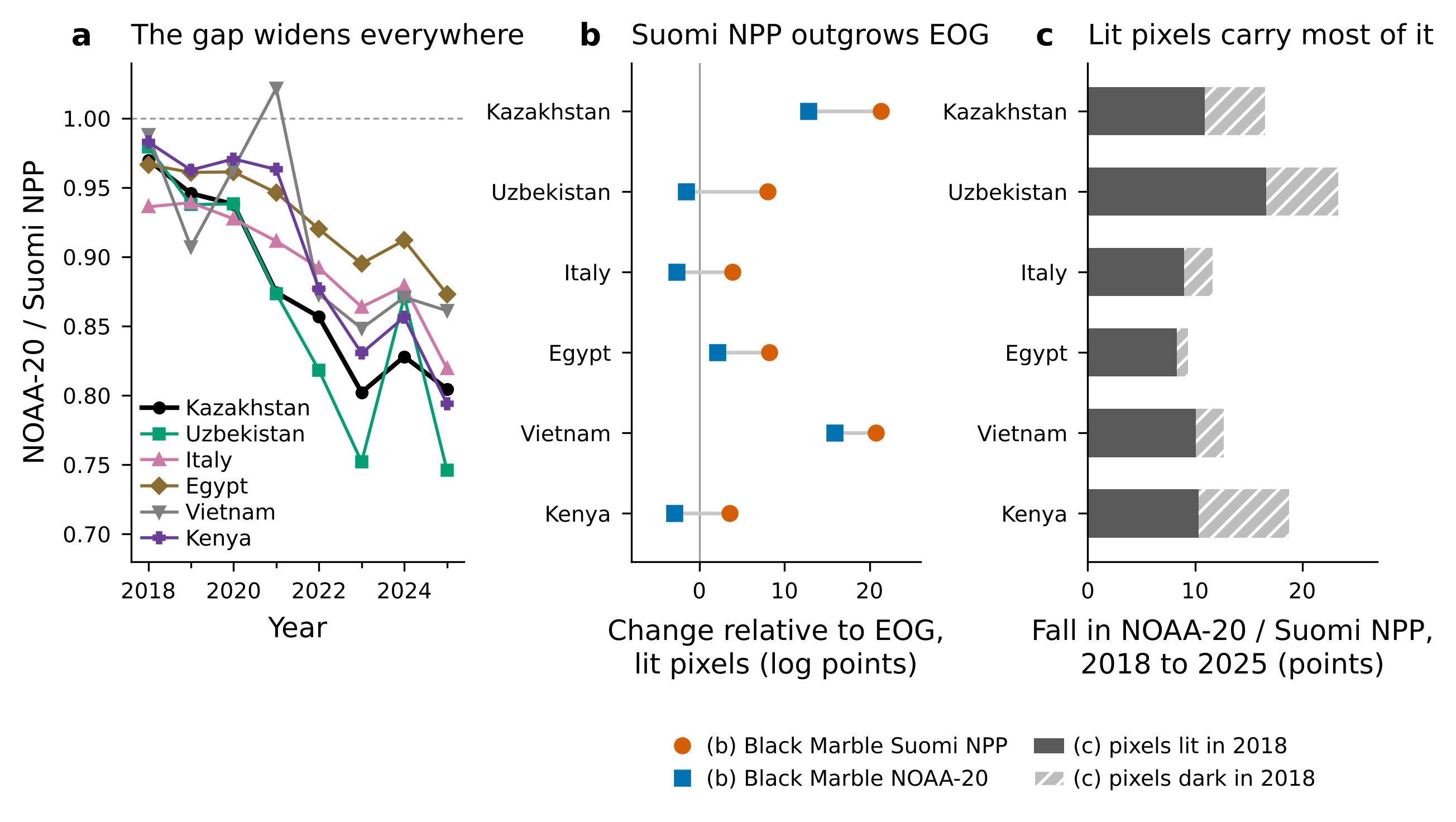}
\caption{The drift in six countries, outside 2\,km of gas-flare sites. (a)
Ratio of NOAA-20 to Suomi NPP light summed over each country's regions, by
year. (b) Change in Black Marble light relative to EOG's between the means of
2019--2020 and 2023--2025, in pixels lit in 2018 (above
0.5\,nW\,cm$^{-2}$\,sr$^{-1}$), for each satellite's Black Marble series; zero
means keeping pace with EOG. (c) Fall in the ratio from 2018 to 2025, split
into the part left when pixels dark in both satellites in 2018 are excluded
(lit) and the rest (dark). Annual near-nadir snow-free Black Marble composites,
quality flags 0--1; EOG annual masked averages, built from Suomi NPP alone
except in 2022.}
\label{fig:xc}
\end{figure}

Table~\ref{tab:xc} and Figure~\ref{fig:xc}a summarise the comparison. In all
six countries NOAA-20 reads less than Suomi NPP, and the gap has widened.
Outside gas flares, the ratio of NOAA-20 to Suomi NPP light, summed over each
country's regions, averaged between 0.934 (Italy) and 0.972 (Kenya) in
2018--2020 and between 0.790 (Uzbekistan) and 0.893 (Egypt) in 2023--2025: a
fall of 7.2\% in Egypt, 8.6\% in Italy, 9.7\% in Vietnam, 14.7\% in Kazakhstan,
14.9\% in Kenya and 17.0\% in Uzbekistan. Over 2018--2025 NOAA-20 reads less
than Suomi NPP in 183 of the 185 regions, the exceptions being Samburu in Kenya
and Ti\^{e}\`{n} Giang in Vietnam; the median region's level shift is
$-12.0\%$, with 10th and 90th percentiles of $-20.7\%$ and $-7.2\%$. Within
regions the log ratio falls by 1.6\% a year in Egypt and by as much as 5.1\% in
Kenya, in every country by more than eight standard errors, and it falls in 183 of
the 185 regions. The timing differs. In Kazakhstan and Uzbekistan the ratio
dropped in 2021; in Vietnam and Kenya it held until 2021 and dropped in 2022;
in Italy and Egypt it declined more gradually. In every country it was lower in
each year from 2022 than in any year of 2018--2020.

\begin{table}[t]
\centering
\caption{The gap between the satellites in six countries, annual Black Marble
composites, 2018--2025, outside 2\,km of gas-flare sites. Snow: median over
regions of the share of Suomi NPP's nights flagged as snow, weighted by light.
Flares: share of Suomi NPP's light within 2\,km of a flare site. Ratio: NOAA-20
over Suomi NPP light summed over the country's regions, mean of the yearly
ratios. Trend: pooled within-region slope of the log ratio, percent a year,
standard error clustered by region in parentheses. Lit: change in the ratio
between 2018--2020 and 2023--2025 in pixels lit in 2018, percent. Dark: points
of the fall in the ratio from 2018 to 2025 that come from pixels dark in both
satellites in 2018. EOG: change in Black Marble light relative to EOG's in lit
pixels between 2019--2020 and 2023--2025, log points.}
\label{tab:xc}
\footnotesize
\setlength{\tabcolsep}{3pt}
\begin{tabular}{lrlrrrrrrrrr}
\toprule
 & & & & & \multicolumn{2}{c}{Ratio} & & & & \multicolumn{2}{c}{EOG} \\
\cmidrule(lr){6-7}\cmidrule(lr){11-12}
Country & Regions & Latitude & \shortstack{Snow\\(\%)} & \shortstack{Flares\\(\%)} & 2018--20 & 2023--25 & \shortstack{Trend\\(\%/yr)} & \shortstack{Lit\\(\%)} & \shortstack{Dark\\(pts)} & \shortstack{Suomi\\NPP} & \shortstack{NOAA\\-20} \\
\midrule
Kazakhstan & 14 & $41$--$55^\circ$\,N & 25.3 & 16.9 & 0.951 & 0.812 & $-2.9$ (0.3) & $-9.2$ & 5.6 & 21.3 & 12.8 \\
Uzbekistan & 14 & $37$--$46^\circ$\,N & 1.3 & 8.0 & 0.952 & 0.790 & $-5.0$ (0.6) & $-10.2$ & 6.7 & 8.0 & $-1.6$ \\
Italy & 20 & $36$--$47^\circ$\,N & 0.1 & 0.0 & 0.934 & 0.854 & $-2.1$ (0.1) & $-6.5$ & 2.7 & 3.9 & $-2.6$ \\
Egypt & 27 & $22$--$32^\circ$\,N & 0.0 & 5.9 & 0.963 & 0.893 & $-1.6$ (0.1) & $-6.1$ & 1.0 & 8.2 & 2.2 \\
Vietnam & 63 & $8$--$23^\circ$\,N & 0.3 & 0.2 & 0.953 & 0.860 & $-2.4$ (0.2) & $-6.9$ & 2.6 & 20.7 & 15.9 \\
Kenya & 47 & $5^\circ$\,S--$5^\circ$\,N & 0.1 & 0.0 & 0.972 & 0.827 & $-5.1$ (0.4) & $-7.1$ & 8.4 & 3.5 & $-2.9$ \\
\bottomrule
\end{tabular}
\end{table}

\subsection{Where the drift arises}

The pixel classes show where in the range of brightness the drift arises
(Table~\ref{tab:xc}, Figure~\ref{fig:xc}c). Two parts can be told apart. First,
in pixels lit in 2018 the ratio fell by 6.1\% (Egypt) to 10.2\% (Uzbekistan)
between 2018--2020 and 2023--2025, and most where lights are dim: the class of
0.5--2\,nW\,cm$^{-2}$\,sr$^{-1}$ drifted most in five countries, by 7.6\% in
Vietnam to 17.6\% in Uzbekistan, and about as much as the brighter classes in
Kazakhstan, while pixels above 50 drifted by 3.4 to 7.9\%. Second, NOAA-20
records far less of the light that appears in pixels dark in both satellites in
2018. By 2025 such pixels showed light in 0.5 to 8.9\% of cases in NOAA-20's
composite against 1.2 to 36.0\% in Suomi NPP's. EOG, whose values do not enter
the 2018 classification, already recorded light in 1.3\% (Egypt) to 27.5\%
(Italy) of these pixels in 2018 and in 2.5 to 32.2\% in 2025; in every country
NOAA-20's share is the lowest of the three. In Italy, where EOG saw light in
more than a quarter of them from the start, the pixels were dark only in Black
Marble; by 2025 Suomi NPP's series recorded light in 36.0\% of them and
NOAA-20's in 2.4\%. Lit pixels carry most of the fall in the ratio from 2018 to
2025 in every country, from 55\% of it in Kenya to 89\% in Egypt; the formerly
dark pixels add 1.0 points in Egypt and up to 8.4 in Kenya, where much of the
growth in light comes from places that were dark.

\subsection{Against an independent product}

In pixels lit in 2018, Black Marble's Suomi NPP light grew faster than EOG's
between 2019--2020 and 2023--2025 in all six countries, by 3.5 log points in
Kenya to 21.3 in Kazakhstan, and Black Marble's NOAA-20 light stayed closer to
EOG's in all six (Table~\ref{tab:xc}, Figure~\ref{fig:xc}b). In Uzbekistan,
Italy, Egypt and Kenya NOAA-20 kept within 3 log points of EOG; in Kazakhstan
and Vietnam EOG grew more slowly than both Black Marble series. Region by
region, over all pixels and in the 171 regions where flares hold less than 5\%
of Suomi NPP's light, NOAA-20 is the closer of the two to EOG in 123: in all of
Kazakhstan's 9 and Uzbekistan's 11, in 18 of Egypt's 22 and 49 of Vietnam's 62,
but in only 13 of Italy's 20 and 23 of Kenya's 47. The exceptions follow the
faint light: where much of the growth in light comes from formerly dark pixels,
NOAA-20 misses light that both products built from Suomi NPP's observations
record.

EOG's composites come from the same Suomi NPP band, with the same spectral
response, so a change in the lamps or in what the band records would move them
as it moves Black Marble's. In lit pixels they move with NOAA-20 instead, which
suggests that this part of the drift arises mainly in how Black Marble's Suomi
NPP series is produced. These data cannot tell which step is responsible. Besides
calibration, the products differ in the nights they use and in how they screen
faint light, and EOG's own series is not a fixed benchmark: its files changed
version after 2021, and its light in Vietnam's brightest pixels fell by 56\%
between 2019 and 2025, against 45\% and 42\% in the two Black Marble series. The
faint part is different: there both products built from Suomi NPP's
observations record light that NOAA-20's Black Marble series largely does not.
Whether NOAA-20 misses faint light or Suomi NPP's band picks up more low-level
signal cannot be told from these data.

\subsection{Candidate explanations}\label{sec:explain}

Several explanations can be ruled out or set aside. The drift does not come
from snow: it is as strong in Egypt, Vietnam and Kenya, where at most 1.5\% of
nights in any region are flagged as snow, as in Kazakhstan, where up to half
are. Nor from short summer nights at high latitude, since annual composites are
used and equatorial Kenya drifts as much as Kazakhstan. Nor from gas flares,
which are excluded throughout and are almost absent in Italy, Vietnam and
Kenya.

A change in the time of observation is unlikely. Suomi NPP's operators
continued to adjust its orbital inclination to hold its local overpass time,
with manoeuvres documented in November 2021 and March 2024
\citep{ospo2021iam, ospo2024iam}.

The instruments' calibration remains a candidate. NASA's ten-year review of
Suomi NPP's Day/Night Band, which runs to mid-2021, finds that the response of
all gain stages has fallen gradually, driven by the low-gain stage, and that
the calibration tracks this fall; the ratios between gain stages stayed stable,
and since 2013 NASA's calibration has agreed with NOAA's operational one to
within 1\% for most detectors. The same review describes NOAA-20's band as very
stable over its first three years \citep{chen2021}. It gives no figure for the
stability of the calibrated night-time radiance, and it ends before most of the
drift found here. In 2022 Suomi NPP's VIIRS had an instrument anomaly in late June,
after which NOAA installed new Day/Night Band gain-ratio and offset tables in
its operational processing \citep{ospo2022viirs}, and the satellite was in safe
mode from 26 July to 20 August, when its data were lost
\citep{earthdata2022safemode}. Collection~2 also applies a yearly spectral
response function to the Suomi NPP product to follow its degradation
\citep{laadsvj146a2}. These events follow the drop of 2021 in Central Asia, and
I could not establish whether NASA's Level~1B calibration, from which Black
Marble is built, changed in the same way.

A change in the lights themselves cannot be the main cause. Because the two
bands' spectral responses differ and Collection~2 does not adjust for this, the
ratio between the satellites depends on the lamps observed: over 2019--2022
NOAA-20 read about 6\% below Suomi NPP over a pixel in Rome, whose street
lights had been converted to LED in 2017, against about 2\% over a pixel in
Dubai \citep{roman2024}. Cities in Kazakhstan have also been replacing sodium
street lamps with LEDs, for example in Atyrau and Ust-Kamenogorsk
\citep{envfinance2021, ebrd2023}. But LED conversion has gone furthest in
cities, so a spectral cause should make the brightest pixels drift fastest,
and in every country they drift no faster than dim ones; in Italy, the brightest
pixels drift least of all (3.6\%). And EOG, which shares Suomi NPP's spectral
response, would have followed Black Marble's Suomi NPP series in lit pixels,
which it does not.

\section{Kazakhstan in detail}\label{sec:kz}

For Kazakhstan I have districts, monthly composites and official regional
accounts, so I examine the gap there in more detail. Unless stated otherwise,
the figures in this section include the pixels of gas flares, as a user who
sums Black Marble over regions would; Section~\ref{sec:xc} excluded them.

\subsection{Regions and districts}\label{sec:pilot}

Table~\ref{tab:pilot} reports the results for Kazakhstan. NOAA-20 annual
totals are lower than Suomi NPP totals in 13 of 14 regions. The median factor
is 0.866, a level shift of $-13.4\%$; the 10th and 90th
percentiles of the shift across regions are $-16.8\%$ and $-6.3\%$.
The year-to-year coefficient of variation of the ratio is between 0.07 and
0.13, and the two series are highly correlated (at least 0.93 in 13 regions);
Section~\ref{sec:stability} shows that most of the variation in the ratio is a
common downward drift. Qyzylorda, with a
correlation of 0.69, and Aqt\"obe, the only region with a factor above
one, are both oil-producing regions where flaring is a large source of light:
pixels within 2\,km of a flare site hold 62\% of Suomi NPP's light in Aqt\"obe
and 41\% in Qyzylorda, against 38\% in Atyrau, 23\% in West Kazakhstan, 11\% in
Mangghystau and at most 2\% in the other regions. Without the pixels within
2\,km of a flare site, Aqt\"obe's factor falls from 1.011 to 0.876 and
Qyzylorda's correlation between the two series rises from 0.69 to 0.99; across
the 14 regions the shift then ranges from $-20.8\%$ to $-9.8\%$. The median gap is well above the instrument-level bias of about
5\% reported by \citet{cao2019}. It is not an artefact of the settings
with which the composites are read: keeping more or fewer quality flags,
requiring more observations per pixel or switching to the all-angle composite
moves the median shift by at most 1.2 percentage points
(Section~\ref{sec:robust}).

\begin{table}[t]
\centering
\caption{Annual Black Marble totals, NOAA-20 (VJ146A4) against Suomi NPP
(VNP46A4), Kazakhstan's 14 regions. Factors $\hat b_i$ from
equation~\eqref{eq:ratio} over 2018--2025 (eight overlapping years), 2018--2021
and 2022--2025. Trend: least-squares slope of the log ratio on the year, in
percent per year; $^{*}$ $|t|>2.45$ (5\% level, 6 degrees of freedom). CV is
the coefficient of variation of the yearly ratio, and the correlation is
between the two satellites' yearly totals. Baseline settings: near-nadir
snow-free composite, quality flags 0--1.}
\label{tab:pilot}
\small
\begin{tabular}{lrrrrrr}
\toprule
 & \multicolumn{3}{c}{Factor $\hat b_i$} & & & \\
\cmidrule(lr){2-4}
Region & 2018--25 & 2018--21 & 2022--25 & \shortstack{Trend\\(\%/yr)} & \shortstack{CV of\\ratio} & Corr. \\
\midrule
North Kazakhstan & 0.792 & 0.875 & 0.757 & $-2.3$ & 0.097 & 0.989 \\
Qostanay & 0.832 & 0.918 & 0.781 & $-3.6$$^{*}$ & 0.107 & 0.969 \\
South Kazakhstan & 0.832 & 0.921 & 0.800 & $-3.1$$^{*}$ & 0.084 & 0.999 \\
East Kazakhstan & 0.833 & 0.911 & 0.791 & $-4.0$$^{*}$ & 0.113 & 0.985 \\
Aqmola & 0.844 & 0.876 & 0.824 & $-2.0$ & 0.071 & 0.986 \\
Zhambyl & 0.854 & 0.948 & 0.795 & $-3.9$$^{*}$ & 0.104 & 0.985 \\
Qaraghandy & 0.855 & 0.919 & 0.812 & $-3.0$$^{*}$ & 0.080 & 0.984 \\
West Kazakhstan & 0.876 & 0.904 & 0.860 & $-2.0$ & 0.096 & 0.952 \\
Pavlodar & 0.879 & 0.887 & 0.874 & $-1.3$ & 0.097 & 0.934 \\
Mangghystau & 0.899 & 0.973 & 0.854 & $-3.2$$^{*}$ & 0.079 & 0.986 \\
Almaty & 0.902 & 1.020 & 0.831 & $-4.7$$^{*}$ & 0.126 & 0.983 \\
Atyrau & 0.909 & 0.976 & 0.863 & $-2.9$$^{*}$ & 0.077 & 0.982 \\
Qyzylorda & 0.948 & 1.000 & 0.897 & $-2.7$$^{*}$ & 0.079 & 0.693 \\
Aqt\"obe & 1.011 & 1.052 & 0.936 & $-1.7$ & 0.118 & 0.953 \\
\bottomrule
\end{tabular}
\end{table}

\begin{figure}[tbp]
\centering
\includegraphics[width=\textwidth]{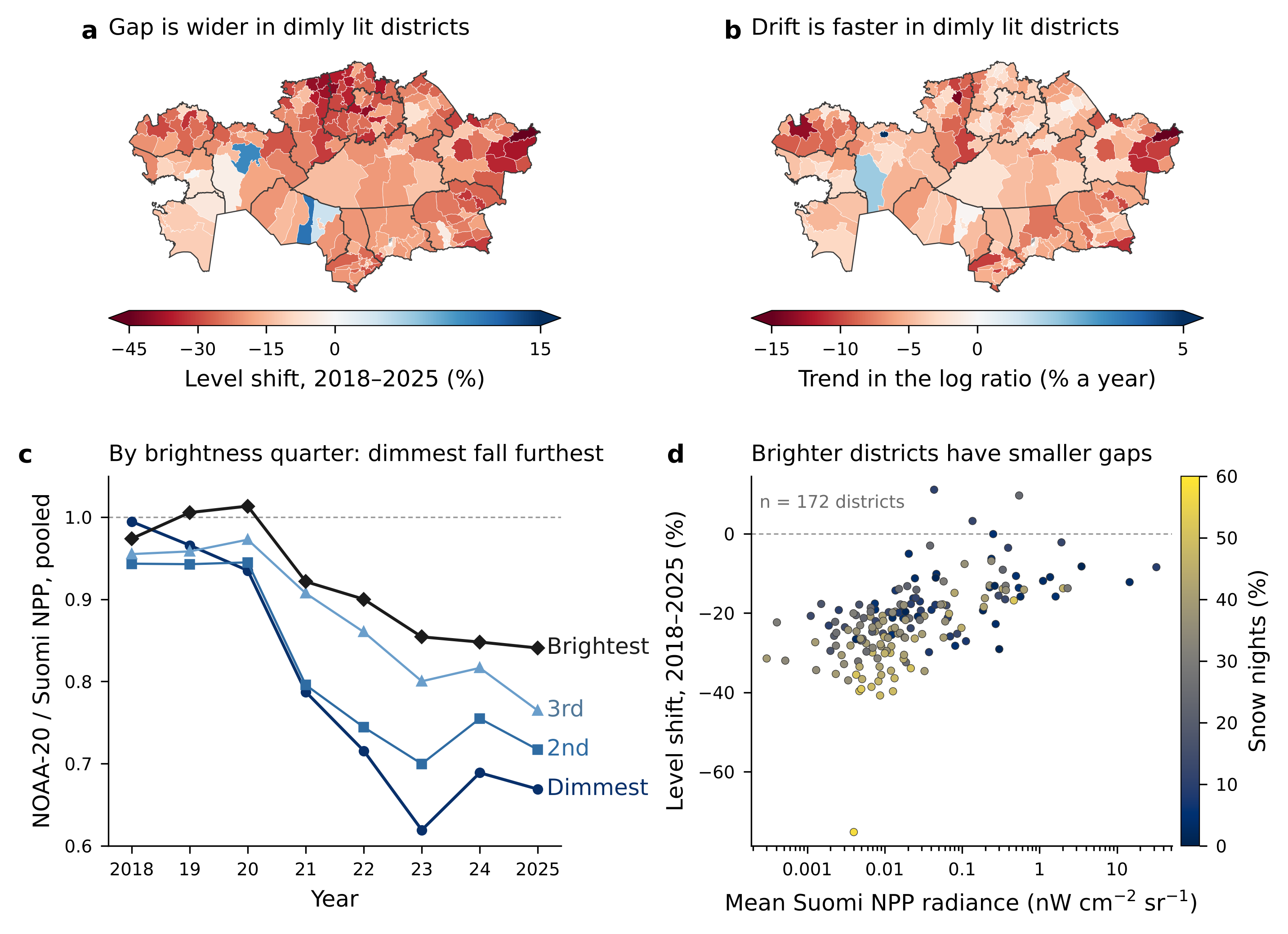}
\caption{The gap and its drift across Kazakhstan's 174 districts. (a) Level
shift of NOAA-20 against Suomi NPP over 2018--2025, from the ratio of summed
annual lights; colours saturate below $-45\%$ and above $+15\%$. (b) Trend of
the yearly log ratio, in percent a year; colours saturate below $-15$ and above
$+5$. Hatched: two small districts with no light in either series; dark lines:
region boundaries. (c) Pooled ratio by year for the districts in each quarter
of mean Suomi NPP radiance (43 districts each). (d) Level shift against mean
radiance, coloured by the share of Suomi NPP nights flagged as snow (172
districts). Near-nadir snow-free annual composites, quality flags 0--1; GADM
level-2 boundaries.}
\label{fig:districts}
\end{figure}

The gap is wider in Kazakhstan's 174 districts than in its regions: the
median district would shift by $-22.0\%$ (interquartile range $-27.7\%$ to
$-16.5\%$), and the median within-district trend is $-5.3\%$ a year
(Figure~\ref{fig:districts}; two small districts with no light in either series
are left out). Both the gap and its drift depend on how brightly a district is
lit. With districts grouped into quarters by mean Suomi NPP radiance, the
pooled ratio was between 0.94 and 1.00 in every quarter in 2018; by 2025 it
had fallen to 0.669 in the dimmest quarter and to 0.841 in the brightest.
Across districts, with standard errors clustered by region, the log factor
rises by 3.8 log points (standard error 0.6) for each unit of log mean
radiance, and the trend by 0.9 percentage points a year (0.2). Brightness and
snow both bear on the level: entered together, they give 2.9 log points (0.45)
per unit of log radiance and $-3.5$ (1.05) per 10 points of snow nights. Snow
does not predict the trend once brightness is included ($0.0$, standard error
0.3), though within regions snowier districts drift somewhat faster ($-2.6$
points a year per 10 points of snow nights, standard error 1.2). Regional
factors therefore average over very different districts, and they are better not
applied to districts or other small units.

\subsection{Stability over time}\label{sec:stability}

\begin{figure}[tbp]
\centering
\includegraphics[width=\textwidth]{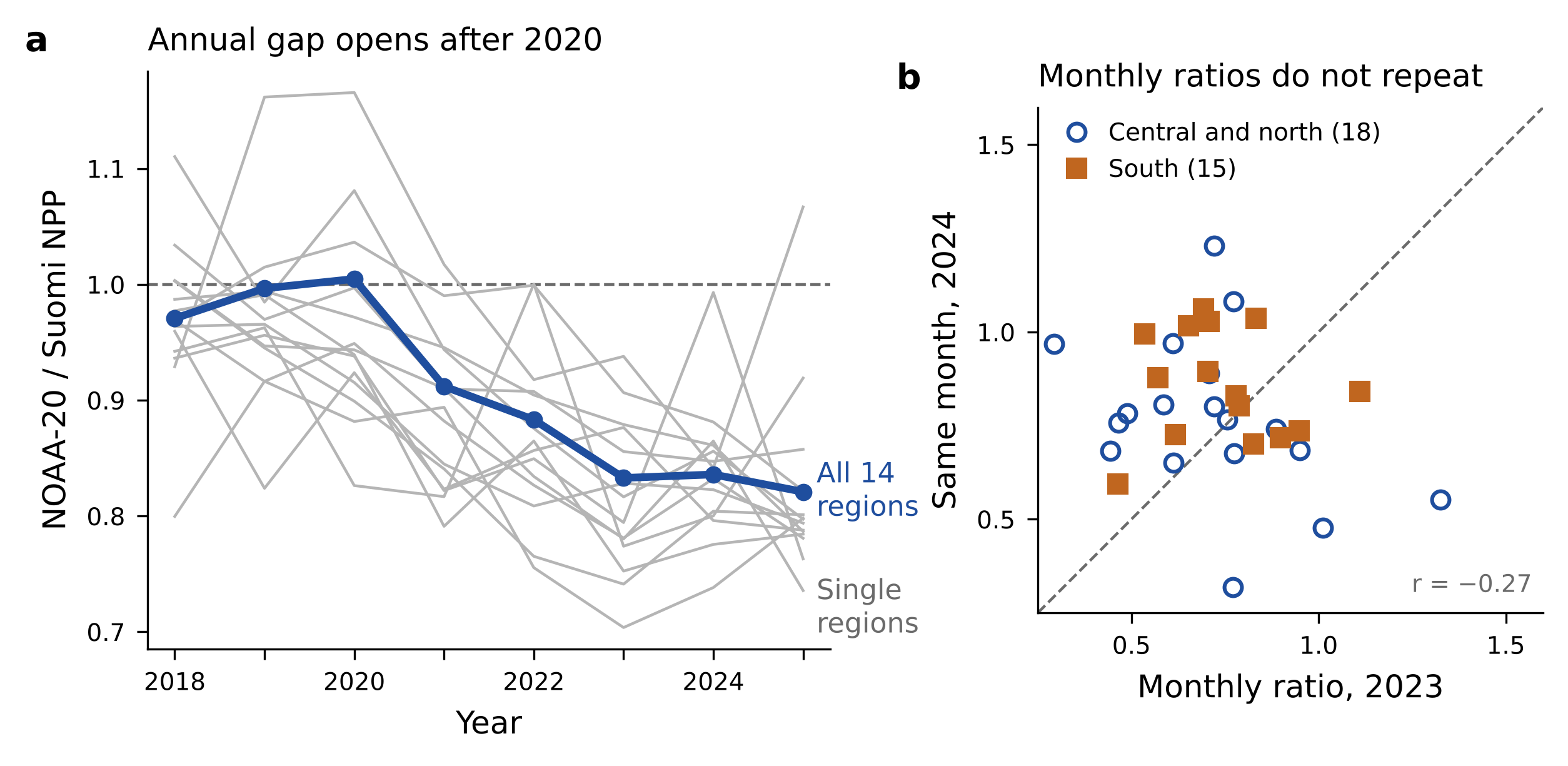}
\caption{Stability of the gap between the satellites. (a) Ratio of NOAA-20 to
Suomi NPP annual totals for each of Kazakhstan's 14 regions (thin lines) and
for their sum (bold), 2018--2025. (b) The same ratio for each region and
calendar month usable in both 2023 and 2024 (33 region-months in seven regions;
usable as defined in Section~\ref{sec:data}); the dashed line marks equal
ratios in both years and $r$ is the correlation of the plotted ratios.
Near-nadir snow-free composites, quality flags 0--1.}
\label{fig:stability}
\end{figure}

The gap has grown over the overlap period (Figure~\ref{fig:stability}a).
Summed over the 14 regions, the ratio of NOAA-20 to Suomi NPP totals was 0.971,
0.997 and 1.005 in 2018--2020, fell to 0.912 in 2021 and 0.883 in 2022, and has
been 0.833, 0.836 and 0.821 in 2023--2025. The decline is shared: the log ratio
falls in all 14 regions, significantly at the 5\% level in nine
(Table~\ref{tab:pilot}), and the pooled within-region trend is $-2.9\%$ a year
(standard error 0.26, clustered by region). The median regional factor is 0.920
for 2018--2021 and 0.828 for 2022--2025, and the later factor is lower in every
region. A factor estimated from all eight overlap years therefore under-corrects
the data nearest the switch: estimated from 2023--2025 alone, the median
region's level shift is $-18.2\%$ rather than $-13.4\%$.

Without the pixels within 2\,km of a flare site the pooled ratio is 0.970 in
2018, 0.946 in 2019, 0.938 in 2020, 0.874 in 2021, 0.857 in 2022, 0.802 in
2023, 0.828 in 2024 and 0.805 in 2025; a 5\,km radius gives almost the same
path. Flares mainly raised the ratio in 2019 and 2020, so without them the
decline looks steadier and starts earlier. Over the flare pixels themselves the
ratio is close to one on average but swings widely from year to year: it was
0.97 in 2018 and between 0.90 and 1.24 afterwards, ending at 1.04 in 2025.
Within the five flaring regions its trend was $-1.0\%$ a year (standard error
0.8), against $-2.6\%$ (0.7) for their other pixels, but between the means of
2018--2020 and 2023--2025 it fell by 8.6\%, as much as elsewhere; the flare
pixels are too noisy to show whether the drift spares them. Flares' share of
Suomi NPP light in Kazakhstan fell from 37\% in 2018 to 7\% in 2025, so part of
the drift in the all-pixel ratio is a change in composition, and the ratio
without flares is the cleaner measure.

\begin{figure}[tbp]
\centering
\includegraphics[width=\textwidth]{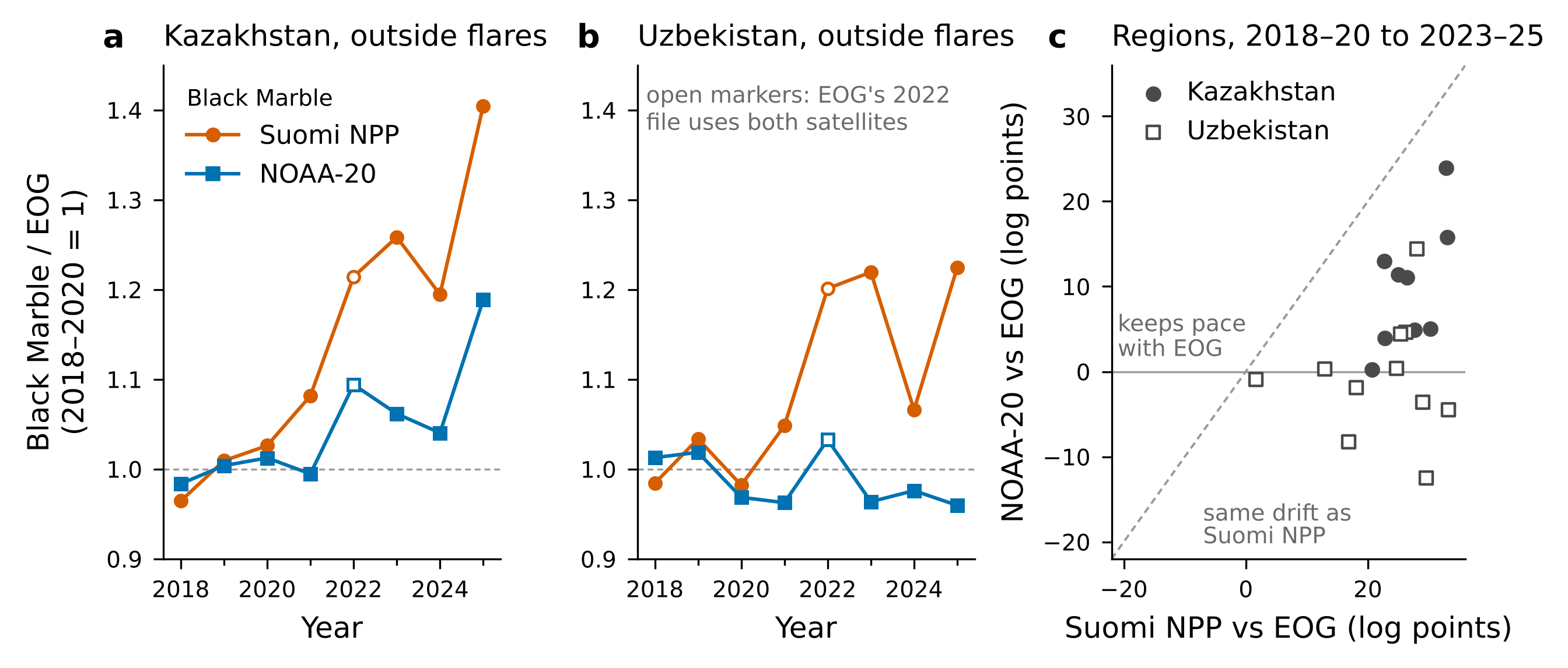}
\caption{Black Marble against an independent product built from Suomi NPP's
observations. (a, b) Black Marble light divided by EOG's, summed over all pixels
more than 2\,km from a flare site and indexed to the 2018--2020 mean, for each
satellite's Black Marble series. EOG's composites use Suomi NPP alone except in
2022 (open markers), when they use both satellites. (c) Change in
$\log(\text{Black Marble}/\text{EOG})$ between the means of 2018--2020 and
2023--2025 in each region without much flaring (9 in Kazakhstan, 11 in
Uzbekistan), all pixels. Points on the solid line have a NOAA-20 series that
keeps pace with EOG; points on the dashed line have one that drifts as Black
Marble's Suomi NPP does. Annual near-nadir snow-free Black Marble composites,
quality flags 0--1; EOG annual masked averages.}
\label{fig:eog}
\end{figure}

Figure~\ref{fig:eog} follows the comparison with EOG over time in Kazakhstan
and its neighbour Uzbekistan, outside flare pixels. Relative to EOG, between
the means of 2018--2020 and 2023--2025, Black Marble's Suomi NPP light rose by
25.4 log points in Kazakhstan and 16.3 in Uzbekistan, and its NOAA-20 light by
9.6 and $-3.3$. In each of their 20 regions without much flaring, NOAA-20 stays
closer to EOG than Black Marble's Suomi NPP does, and across Kazakhstan's nine
the difference is unrelated to snow (Spearman correlations with the share of
snow nights of $-0.37$ for Suomi NPP and 0.17 for NOAA-20). In 2021, the year
the gap opened in both countries, Kazakhstan shows the pattern most plainly:
Black Marble's Suomi NPP rose by 8\% relative to EOG while NOAA-20 kept pace.
In Uzbekistan that year the first rose by 5\% and the second fell by 4\%.

\subsection{Faint light}

\begin{figure}[t]
\centering
\includegraphics[width=\textwidth]{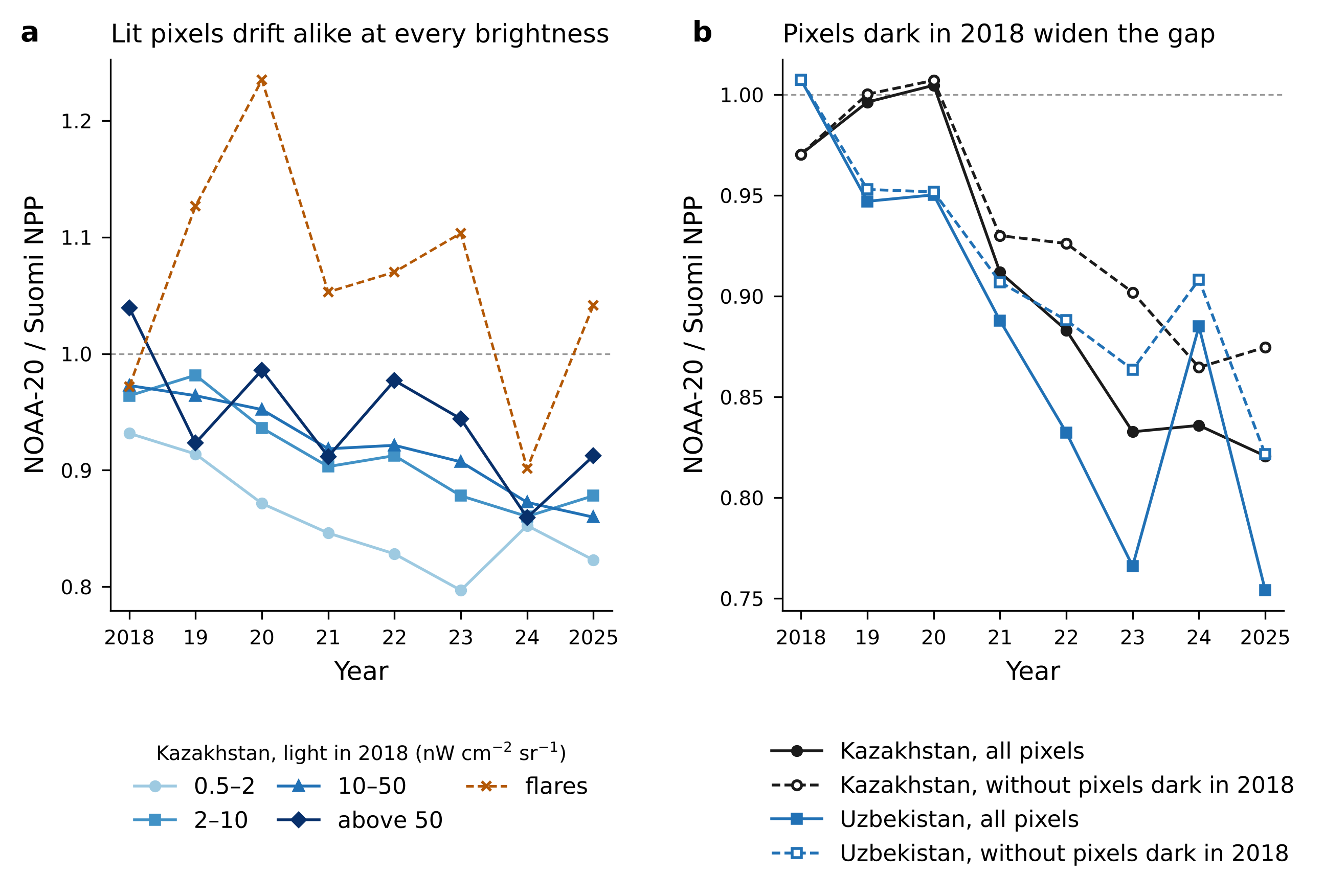}
\caption{Where in the range of brightness the drift arises. (a) Ratio of
NOAA-20 to Suomi NPP light, summed within classes of pixels fixed by their 2018
radiance (averaged over both satellites), Kazakhstan; pixels within 2\,km of a
flare site form their own class. (b) Ratio over all pixels and over all pixels
except those dark in both satellites in 2018, Kazakhstan and Uzbekistan; the
distance between each solid and dashed line is the part of the gap that comes
from formerly dark pixels. Annual near-nadir snow-free composites, quality flags
0--1.}
\label{fig:faint}
\end{figure}

In Kazakhstan the lit pixels drift alike at every brightness
(Figure~\ref{fig:faint}a). Between the means of 2018--2020 and 2023--2025 the
ratio fell by 9.0\% in pixels with 0.5--2\,nW\,cm$^{-2}$\,sr$^{-1}$ in 2018,
9.2\% in those with 2--10, 8.6\% in those with 10--50 and 7.9\% in those above
50. Of the pixels dark in both satellites in 2018, 1.21\% show light in Suomi
NPP's 2025 composite against 0.46\% in NOAA-20's; the two were level until 2020
(0.15\% and 0.13\%) and part from 2021 (0.36\% and 0.18\%), the year the gap
opened. By 2025 these pixels hold 13.5\% of Suomi NPP's light in Kazakhstan
against 7.8\% of NOAA-20's. Without them, the national ratio over all pixels
falls from 0.970 in 2018 to 0.875 in 2025 instead of 0.821: of the 15.0-point
fall, 9.6 points come from lit pixels and 5.4 from pixels that were dark
(outside flare pixels, as in Table~\ref{tab:xc}, 10.9 and 5.6 of 16.5). In
Uzbekistan the split over all pixels is 18.6 and 6.7 points of a 25.3-point
fall (Figure~\ref{fig:faint}b). Because formerly dark pixels make up most of a
dimly lit district, the faint part explains why such districts drift fastest.

\subsection{Snow}

Snow exposure varies widely. Weighted by light, 1.5\% of
Suomi NPP's nights were flagged as snow in Mangghystau and 3.5\% in South
Kazakhstan, against 38--50\% in Pavlodar, Qostanay, Aqmola and North
Kazakhstan; across the 174 districts it rises with latitude (Spearman
correlation 0.89). In Uzbekistan's regions it is at most 2.2\%. The two
satellites mostly agree about snow: the median absolute difference in the share of snow
nights is 2.1 percentage points for Kazakhstan's region-years and 0.2 for
Uzbekistan's.

Snow is associated with the level of the gap. Regions with more snow nights
have lower ratios (Spearman correlation $-0.60$ across the 14 regions, $-0.67$
across the nine without much flaring); among those nine, the ratio is about 1.3
log points lower for every 10 points of snow nights. Within regions, with year effects, the ratio is 3.2 log
points lower in a year with 10 more points of snow nights (standard error 1.1;
4.2 and 1.2 without the flaring regions), and higher in years when NOAA-20
flags more nights as snow than Suomi NPP does (4.3 log points per 10 points,
standard error 1.7). The two measures cannot be told apart when entered
together. The sign of the second is the opposite of what snow misclassified as
snow-free would produce \citep{wang2021}, so these associations do not identify
a mechanism. Snow exposure moves by a median of 4.8 points from year to year
within a region, so it adds about 1.5 log points of noise to annual ratios.

Snow does not explain the drift. In the five regions where fewer than 10\% of
nights are snowy (three of them flaring regions) the pooled ratio fell from 0.994 in 2018 to 0.801 in 2025, a
within-region trend of $-3.2\%$ a year (standard error 0.2); in the six regions
where more than 30\% are snowy it fell from 0.952 to 0.812, $-2.7\%$ a year
(0.5). Uzbekistan, with almost no snow, shows the same drift. The snowy regions
start lower, which matches the cross-section above.

\subsection{Monthly coverage and seasonality}

In the monthly comparison for seven regions, only 37 of 84 region-months in
2024, and 40 in 2023, had from both satellites a valid observation over at
least 95\% of the region and a mean of at least three usable nights per pixel.
The five central and northern regions (Aqmola, North Kazakhstan, Pavlodar,
Qaraghandy, Qostanay) had no such month from November to March in either year,
when snow covers the ground, and only 3 (2024) and 6 (2023) of 15 between May
and July, when nights are short.

Because the annual ratio itself changes from year to year, I compare the factor
from a year's usable months with the annual factor of the same year. In the two
southern regions they were close in 2024 (South Kazakhstan 0.830 against 0.832;
Zhambyl 0.845 against 0.865) and further apart in 2023 (0.758 against 0.781;
0.708 against 0.780). In the central and northern regions they differed widely
in both years (Pavlodar 0.630 against 0.800 in 2024; North Kazakhstan 0.484
against 0.704 in 2023). The median absolute difference was 8.3 percentage
points in 2023 and 2.9 in 2024.

Monthly ratios also fail to repeat from one year to the next
(Figure~\ref{fig:stability}b). For the 33 region-months usable in both years,
the 2023 and 2024 ratios are not positively correlated ($r=-0.27$) and differ by
a median of 24 percentage points. The regional factors from usable months
differ between the two years by a median of 7.3 points, and by 39 in North
Kazakhstan. A monthly correction estimated in one year cannot be carried to
another.

\begin{figure}[t]
\centering
\includegraphics[width=\textwidth]{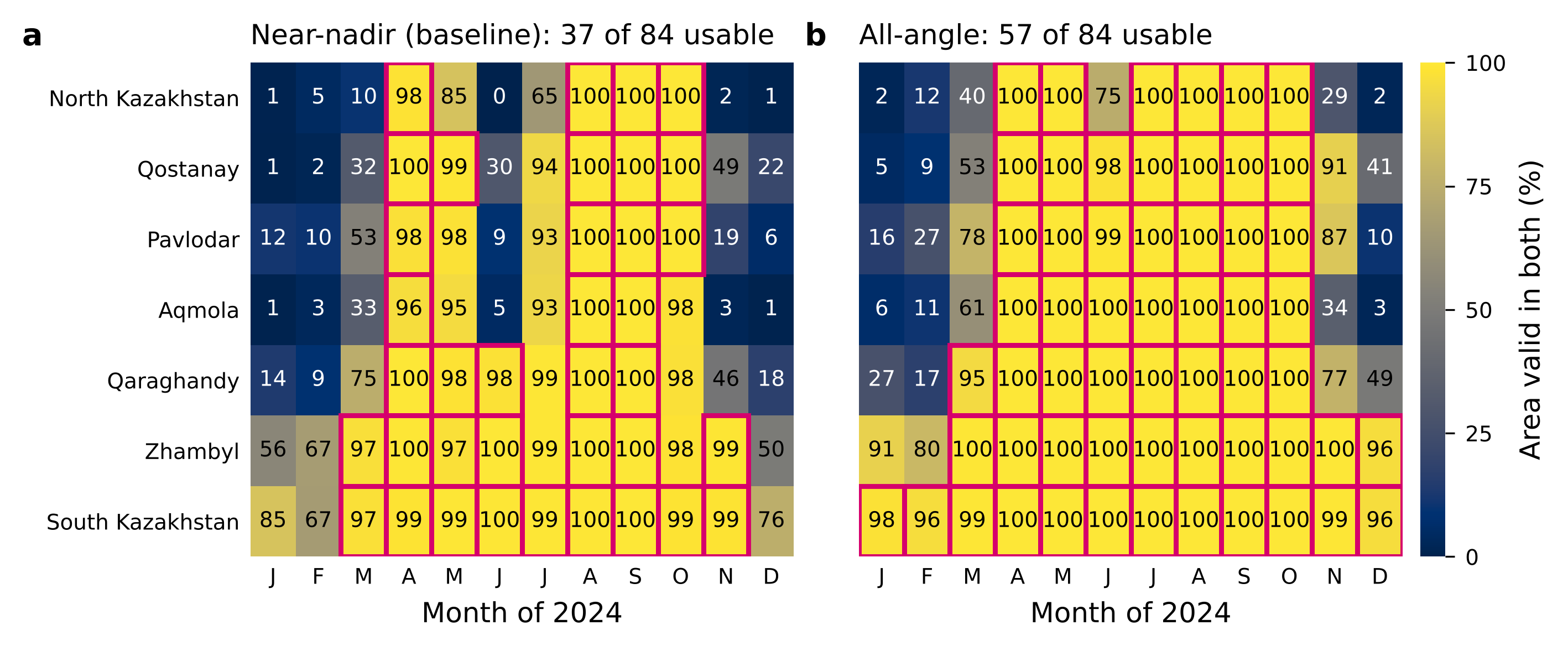}
\caption{Monthly coverage of seven regions of Kazakhstan by the two
satellites, 2024, for the near-nadir (a) and all-angle (b) snow-free
composites. Each cell gives the smaller of the two satellites' shares of the
region's area with a valid observation (quality flags 0--1), in percent.
Outlined cells are usable: both satellites cover at least 95\% of the area
with a mean of at least three usable nights per pixel. Regions are ordered from
north to south.}
\label{fig:coverage}
\end{figure}

Figure~\ref{fig:coverage} shows where the months are lost. In winter the
snow-free composite is nearly empty in the north. In June the near-nadir
composite covers less than a third of the four northernmost regions, and in May
and July it covers most of their area but, in seven of these eight
region-months, with fewer than three nights per pixel on average. The
all-angle composite, which admits observations at wider viewing angles, keeps
almost all of May to July and raises the number of usable region-months from
37 to 57 in 2024 (40 to 61 in 2023), but it gains few winter months. The months
it adds come at a cost: the month-to-month ratio between the satellites is
about twice as variable (median coefficient of variation over region-years 0.41
against 0.21 for the near-nadir composite), and the factor from its usable
months departs further from the same year's annual factor (median 20.5
percentage points against 7.7). In 2023 the all-angle factors were 25 to 48
points too low in six of the seven regions: that year Suomi NPP's all-angle
composite was much brighter than its near-nadir composite (median ratio 1.52
over region-months, against 1.23 in 2024), while NOAA-20's was not (1.12 and
1.18).

\subsection{Correction factors with uncertainty}

\begin{figure}[t]
\centering
\includegraphics[width=\textwidth]{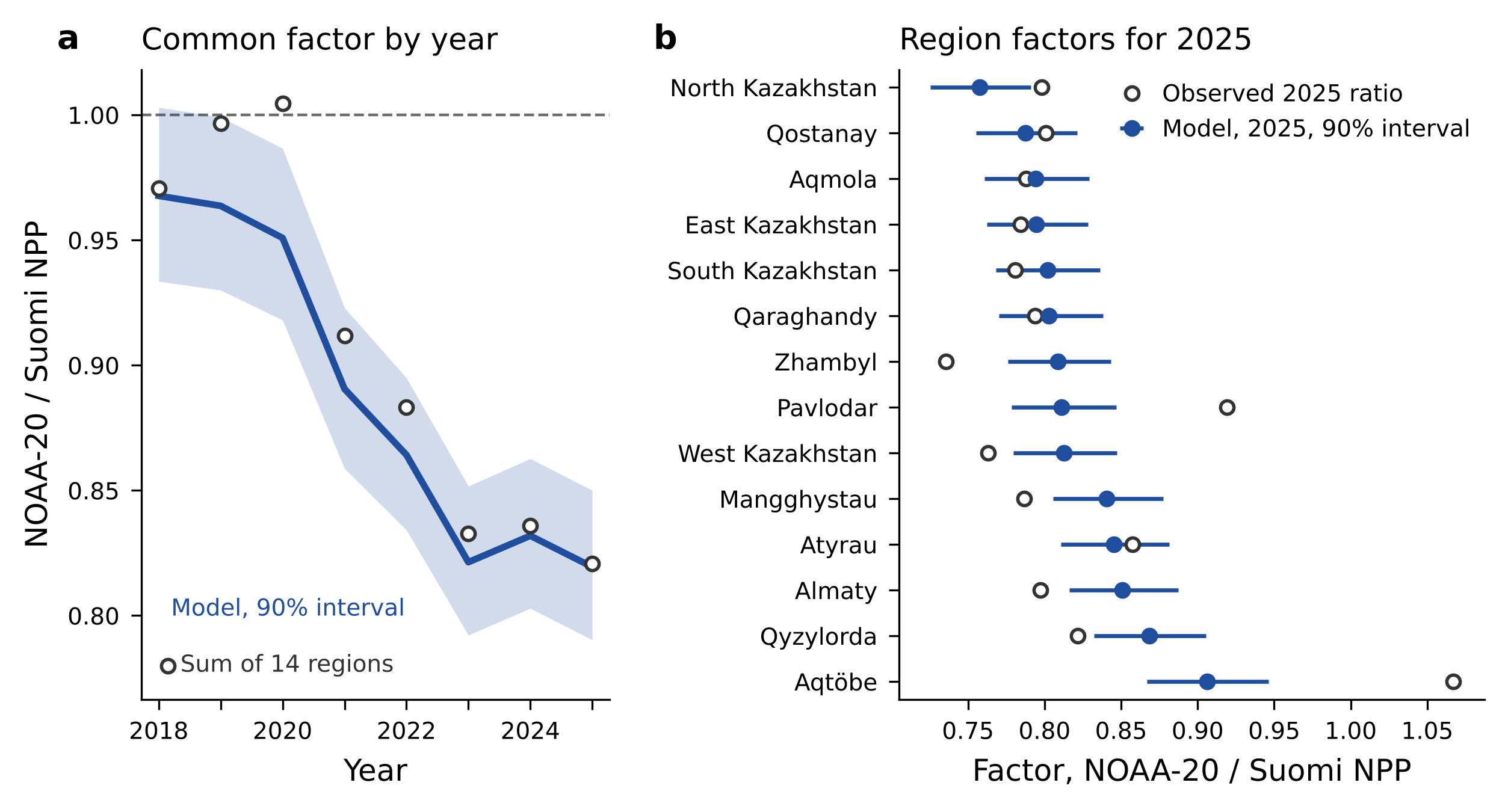}
\caption{The annual calibration model. (a) Common factor
$\exp(\mu+\lambda_t)$, posterior median and 90\% interval, with the ratio of
totals summed over the 14 regions (open circles). (b) Each region's 2025 factor
$b_{i,2025}$, posterior median and 90\% interval (filled), with the observed
2025 ratio (open circles). Model~\eqref{eq:model} without month terms, fitted to
2018--2025; near-nadir snow-free composites, quality flags 0--1.}
\label{fig:model}
\end{figure}

Figure~\ref{fig:model}a shows the common factor $\exp(\mu+\lambda_t)$ from the
annual model. It falls from 0.968 (90\% interval 0.934--1.003) in 2018 to 0.819
(0.790--0.850) in 2025 and follows the observed sums closely. The year-to-year
steps have a standard deviation of 0.049 on the log scale (90\% interval
0.027--0.084), similar to the spread between regions (0.056; 0.036--0.083) and
to the residual noise (0.063; 0.056--0.072). The 2025 factors range from 0.757
in North Kazakhstan to 0.906 in Aqt\"obe, with 90\% intervals about 7
percentage points wide (Figure~\ref{fig:model}b). Because they are pooled
towards the common path, single-year outliers such as Aqt\"obe (observed ratio
1.067 in 2025) and Pavlodar (0.919) are pulled in. The sampler ran without
divergent transitions and with $\hat R\le1.003$, and the REML fit gives the same
year path to within 0.008 and the same region effects (correlation 1.00).

The monthly model, fitted to the 77 usable region-months of 2023 and 2024, finds
little structure to calibrate. The residual standard deviation is 0.26 (90\%
interval 0.23--0.30) on the log scale, four times the annual one, while the
calendar-month effects (0.07; 0.01--0.17) and their regional variation (0.04;
0.00--0.10) are small and poorly determined. The intercept implies a factor of
0.73 (0.65--0.81) for the usable months of 2023, below the annual factor of that
year. Month-specific corrections are therefore not identified from two years of
data, which agrees with the failure of monthly ratios to repeat
(Section~\ref{sec:stability}).

\subsection{Consequences for estimates}

Table~\ref{tab:placebo} reports the placebo results. With year effects, the
switch matters most when the treated group lines up with the gap. For the five
oil-producing regions the naive series moves the post-switch effect by 8.7
percentage points; dividing by the 2018--2021 ratio estimator cuts this to 2.3
points, and by the model's 2021 factor to 3.7 points. Over all 3432 random
groups the naive switch moves the effect by 2.6 points on average (95th
percentile 6.1), and splicing cuts this to 2.1 (4.9) and 1.9 (4.6) points. These
shifts are small beside the sampling uncertainty of a 14-region panel: the
standard error of the oil-region effect is about 20 points, and the share of
random groups with an effect significant at the 5\% level is 1.2\% for Suomi NPP
alone and 1.3\% for every switched series. Calibration uncertainty adds little
here: it accounts for 0.6\% of the total variance of the oil-region estimate.

Without year effects the picture changes. From 2021 to 2022 lights grew by 11.9
log points on average in the Suomi NPP series. The naive switch turns this into
a fall of 2.4 points. Dividing by the 2018--2021 ratio estimator gives growth of
3.8 points, a third of the true value, because the gap kept widening after
2021; the model's 2021 factor, which follows the path of the gap, gives 9.1
points.

Regressions of regional GDP on lights are far less sensitive to the switch
(Table~\ref{tab:gdp}). In levels, the elasticity is 0.121 on Suomi NPP data,
0.121 with the naive switch and between 0.107 and 0.116 for the other series;
in growth rates it is 0.055 on Suomi NPP data and between 0.040 and 0.047 for
the others. Every difference from Suomi NPP is less than half a standard error.
Year effects absorb the common part of the gap, and the region-specific part
mostly adds noise: the naive switch raises the standard error of the levels
elasticity from 0.033 to 0.042. Dropping one region at a time moves the levels
elasticity within 0.10--0.14 for Suomi NPP and within 0.10--0.15 for the naive
switch. With only 14 regions this benchmark cannot separate the corrections
from one another; it shows that a naive switch does not bias a lights--GDP
elasticity estimated with year effects.

The placebo takes Suomi NPP as the series a single satellite would have given.
Section~\ref{sec:xc} suggests that Black Marble's Suomi NPP series itself
drifts after 2020, so the placebo measures how well a splice restores
consistency with Suomi NPP rather than accuracy.

\begin{table}[t]
\centering
\caption{Placebo switch from Suomi NPP to NOAA-20 in 2022, 14 regions,
2018--2025. Post effect: mean of the post-switch event-study coefficients
$\bar\beta$ in percentage points, with standard errors clustered by region in
parentheses; for the model splice, the mean and total standard error over 200
posterior draws by Rubin's rules. Shift: difference from Suomi NPP alone.
Random groups: absolute shift over all 3432 choices of 7 of the 14 regions, and
the share of groups with $|t|$ above the 5\% critical value of $t_{13}$.
Growth: mean change in log lights from 2021 to 2022, without year effects, in
log points.}
\label{tab:placebo}
\small
\setlength{\tabcolsep}{4pt}
\begin{tabular}{lrrrrrr}
\toprule
 & \multicolumn{2}{c}{Oil-producing regions} & \multicolumn{3}{c}{Random groups} & \\
\cmidrule(lr){2-3}\cmidrule(lr){4-6}
Series & Post effect & Shift & \shortstack{Mean\\$|$shift$|$} & \shortstack{95th pct.\\$|$shift$|$} & \shortstack{Share\\significant} & Growth \\
\midrule
Suomi NPP alone & $-32.0$ (19.6) & -- & -- & -- & 1.2\% & 11.9 \\
Naive switch & $-23.3$ (17.8) & 8.7 & 2.6 & 6.1 & 1.3\% & $-2.4$ \\
Spliced, 2018--21 ratio & $-29.8$ (20.1) & 2.3 & 2.1 & 4.9 & 1.3\% & 3.8 \\
Spliced, model 2021 factor & $-28.3$ (19.9) & 3.7 & 1.9 & 4.6 & 1.3\% & 9.1 \\
\bottomrule
\end{tabular}
\end{table}

\begin{table}[t]
\centering
\caption{Elasticity of gross regional product with respect to lights, 14
regions of Kazakhstan. Levels: log GRP at current prices on log lights with
region and year effects, 2018--2020 and 2022--2025. Growth: real GRP growth
from official volume indices on the change in log lights with year effects,
2019, 2020 and 2022--2025. Standard errors clustered by region in parentheses;
95\% intervals use $t_{13}$. Model splice: mean and total standard error over
200 posterior draws by Rubin's rules. The switch is placed in 2022.}
\label{tab:gdp}
\small
\begin{tabular}{lrrrr}
\toprule
 & \multicolumn{2}{c}{Levels ($n=98$)} & \multicolumn{2}{c}{Growth ($n=84$)} \\
\cmidrule(lr){2-3}\cmidrule(lr){4-5}
Series & Elasticity & 95\% interval & Elasticity & 95\% interval \\
\midrule
Suomi NPP alone & 0.121 (0.033) & [0.050, 0.192] & 0.055 (0.022) & [0.008, 0.103] \\
NOAA-20 alone & 0.107 (0.038) & [0.025, 0.189] & 0.040 (0.020) & [$-0.004$, 0.084] \\
Naive switch & 0.121 (0.042) & [0.031, 0.211] & 0.047 (0.023) & [$-0.002$, 0.096] \\
Spliced, 2018--21 ratio & 0.112 (0.037) & [0.032, 0.192] & 0.044 (0.022) & [$-0.003$, 0.092] \\
Spliced, model 2021 factor & 0.116 (0.037) & [0.037, 0.196] & 0.046 (0.022) & [$-0.001$, 0.094] \\
\bottomrule
\end{tabular}
\end{table}

\section{Robustness}\label{sec:robust}

For Kazakhstan, Table~\ref{tab:settings} repeats the annual comparison under five other
settings for reading the composites, and reports the monthly coverage under
each. The annual gap is insensitive to the quality flags kept and to the
minimum number of observations: in every such setting the median shift is
$-13.4\%$ and no region's factor moves by more than 0.4 percentage points.
Keeping flag~2 changes nothing at all, because every pixel flagged as
gap-filled had no observation in the period, and such pixels are treated as
missing in every setting. The all-angle composite widens the median gap by
1.2 percentage points, and the largest change in a region's factor is 3.3
points (Almaty); the ordering of regions is largely preserved (rank
correlation 0.94 with the baseline factors), but the correlation between the
two satellites' yearly series in Qyzylorda falls from 0.69 to 0.33.

Monthly data are far more sensitive. Strict quality settings leave few usable
months: over 2023 and 2024, keeping only flag~0 leaves 5 of 168 region-months,
and requiring three observations per pixel leaves 35. Requiring more nights
brings the monthly factors closer to the annual ones (median deviation 4.1
percentage points with three nights, against 7.7 in the baseline) but halves
the usable months. The all-angle composite adds months but, as
Section~\ref{sec:kz} shows, with noisier ratios and larger deviations.

\begin{table}[t]
\centering
\caption{The gap under different settings for reading the composites.
Annual columns: 14 regions, 2018--2025; factor and shift as in
Table~\ref{tab:pilot}, summarised across regions; the last annual column is
the largest absolute change in a region's factor relative to the baseline, in
percentage points. Monthly columns: seven regions, 2023 and 2024; usable
region-months as defined in Section~\ref{sec:data}; CV is the median over
region-years of the coefficient of variation of the month-to-month ratio over
usable months; Dev.\ is the median over region-years of the absolute difference
between the factor from usable months and the same year's annual factor, in
percentage points (neither computed where usable months are too few).}
\label{tab:settings}
\small
\setlength{\tabcolsep}{4pt}
\begin{tabular}{lrrrrrrrr}
\toprule
 & \multicolumn{5}{c}{Annual} & \multicolumn{3}{c}{Monthly, 2023--24} \\
\cmidrule(lr){2-6}\cmidrule(lr){7-9}
Setting & \shortstack{Median\\factor} & \shortstack{Median\\shift (\%)} & \shortstack{P10\\(\%)} & \shortstack{P90\\(\%)} & \shortstack{Max.\ change\\(pp)} & \shortstack{Usable\\of 168} & CV & \shortstack{Dev.\\(pp)} \\
\midrule
Baseline: near-nadir, flags 0--1 & 0.866 & $-13.4$ & $-16.8$ & $-6.3$ & 0.0 & 77 & 0.21 & 7.7 \\
Flag 0 only (R2) & 0.866 & $-13.4$ & $-16.8$ & $-6.1$ & 0.4 & 5 & -- & -- \\
Flags 0--2 (R2) & 0.866 & $-13.4$ & $-16.8$ & $-6.3$ & 0.0 & 77 & 0.21 & 7.7 \\
At least 2 nights (R4) & 0.866 & $-13.4$ & $-16.8$ & $-6.2$ & 0.3 & 62 & 0.16 & 5.5 \\
At least 3 nights (R4) & 0.866 & $-13.4$ & $-16.8$ & $-6.1$ & 0.3 & 35 & 0.14 & 4.1 \\
All-angle composite (R3) & 0.854 & $-14.6$ & $-17.8$ & $-7.5$ & 3.3 & 118 & 0.41 & 20.5 \\
\bottomrule
\end{tabular}
\end{table}

\paragraph{Gas flares.} Removing the pixels within 2 or 5\,km of the flare
sites moves the median level shift in Kazakhstan from $-13.4\%$ to $-14.6\%$
and $-14.9\%$, and in Uzbekistan from $-16.1\%$ to $-17.2\%$ and $-17.1\%$. In
Egypt, where flares hold 5.9\% of Suomi NPP's light, it stays at $-6.8\%$
with the 2\,km buffer and moves to $-7.1\%$ with the 5\,km one, and in Italy,
Vietnam and Kenya it does not change at one decimal place. The drift remains in
every country (Section~\ref{sec:xc}).

\paragraph{Extraction.} The Suomi NPP regional sums computed by the
\texttt{blackmarbler} package from the same files differ from mine by less than
0.01\% in all 112 region-years of Kazakhstan.

\section{Recommendations for users}\label{sec:guidance}

Table~\ref{tab:guidance} sums up what the results imply for a researcher
whose panel crosses the switch. From them I draw eight recommendations. They
rest on six countries and eight overlap years, so users should weigh them
against their own setting.
\begin{enumerate}
  \item Avoid switching satellites without a correction, even with year fixed
        effects: the region-specific part of the gap remains, and in every
        country studied here the gap has grown.
  \item Choose deliberately which satellite the spliced series follows.
        Splicing with factors from the last overlap years keeps the series on
        the Suomi NPP scale and carries the drift of Black Marble's Suomi NPP
        series since 2020 into it; this suits comparisons with earlier work
        built on Suomi NPP. For growth over the overlap years and after, the
        evidence of Section~\ref{sec:xc} favours following NOAA-20 from 2018,
        when the two satellites still agreed within a few percent, and scaling
        earlier Suomi NPP years to it with factors from 2018--2020, which
        assumes that Suomi NPP's series was stable before 2018. The choice
        matters: outside flares, light grew between 2018--2020 and 2023--2025
        by 67 log points in Kazakhstan according to Black Marble's Suomi NPP
        series, by 51 according to its NOAA-20 series and by 42 according to
        EOG. Where growth over these years matters, I recommend reporting both
        versions.
  \item Whichever satellite the series follows, region-specific factors are
        best estimated from the years next to the splice, or taken from the
        model for those years, with their uncertainty carried into the
        estimates. A factor averaged over the whole overlap is biased at both
        ends, because the gap has grown.
  \item In dimly lit or electrifying regions, it is worth checking growth
        against an independent product: NOAA-20's Black Marble series records
        much less of the faint light that appears in places that were dark.
  \item For monthly panels at high latitude, I recommend checking the valid
        share by region and calendar month before modelling, and preferring
        annual or seasonal aggregates where winter and midsummer months are
        thin.
  \item Monthly corrections are best not carried from one year to another,
        because monthly ratios do not repeat between years.
  \item Regional factors are better not applied to districts or other small
        units. The gap and its drift are largest where lights are dim, so such
        units are better served by their own factors, or by a model with
        brightness as a covariate.
  \item The near-nadir composite with quality flags 0--1 is a reasonable
        default. Tightening the quality or observation thresholds does not
        change the annual gap and leaves too few monthly observations; the
        all-angle composite recovers summer months but with noisier ratios
        between the satellites.
\end{enumerate}

\begin{table}[t]
\centering
\caption{Recommended practice for a Black Marble panel that crosses the
Suomi NPP to NOAA-20 switch.}
\label{tab:guidance}
\small
\begin{tabular}{p{0.38\textwidth}p{0.55\textwidth}}
\toprule
Situation & Recommendation \\
\midrule
Panel ends before November 2026 & One satellite throughout. Suomi NPP keeps
continuity with earlier work; check growth after 2020 against NOAA-20 or EOG,
which grew more slowly (Section~\ref{sec:xc}). \\
Annual panel across the switch, with year effects & Splice with region-specific
factors: follow NOAA-20 from 2018 for growth since 2020, or Suomi NPP's last
overlap years for continuity with earlier work; propagate the factors'
uncertainty (Section~\ref{sec:propagation}). \\
Annual panel across the switch, without year effects (trends, growth rates,
comparisons with national accounts) & As above; here the common part of the gap
also biases the estimates, by 11 to 21\% in levels for 2023--2025 in the six
countries, and the choice of satellite changes the growth rates. \\
Dimly lit or electrifying regions & Check growth against EOG; NOAA-20 records
much less new faint light. \\
Monthly panel, low latitude & Use usable months only, and scale them with the
same year's annual factor rather than month-specific factors. \\
Monthly panel, high latitude & Aggregate to seasons or years; avoid carrying
monthly factors from one year to another. \\
Districts or other small, dimly lit units & Estimate factors for the units
themselves; the gap and its drift are larger where lights are dim
(Figure~\ref{fig:districts}). \\
Choice of composite and quality flags & Near-nadir snow-free composite, flags
0--1; the annual gap does not depend on this choice. \\
\bottomrule
\end{tabular}
\end{table}

\section{Conclusion}\label{sec:concl}

The end of Suomi NPP forces every long nighttime-light panel built from Black
Marble to cross from one satellite to another. In six countries from the
equator to $55^\circ$\,N, the two satellites' annual composites drift apart:
outside gas flares NOAA-20 read 3 to 7\% less than Suomi NPP in 2018--2020 and
11 to 21\% less in 2023--2025, and the ratio fell in 183 of 185 regions. The
drift does not depend on snow, latitude, flaring or the kind of lighting, nor
on how the composites are read. It has two parts. Lit areas drift by 6 to
10\%, most where lights are dim, and NOAA-20 records far less of the faint light
that appears in places dark in 2018, which adds 1 to 8 points. In lit areas an
independent product built from Suomi NPP's own observations follows NOAA-20
rather than Black Marble's Suomi NPP series, so that part of the drift appears
to arise in how the Suomi NPP series is produced. Which step of its production
is responsible remains open, and so does the source of the faint part.

In Kazakhstan, studied in detail, the gap is widest in dimly lit districts, and
monthly data at high latitude are missing for much of the year and give ratios
that do not repeat between years. A naive switch is nearly harmless for some
designs and badly misleading for others. In an event study with year effects and
random treatment groups it shifts estimates by a few points, well within their
sampling error; for treatment groups that line up with the gap, and above all
for growth rates and other analyses without year effects, it can reverse the
sign of the result. Splicing with region-specific factors removes most of the
error, and the calibration model gives those factors with honest uncertainty.
Regressions of regional GDP on lights with year effects are robust to the
switch. Because much of the drift lies in the Suomi NPP series, the satellite
that a spliced series follows also matters, and growth since 2020 measured with
Black Marble's Suomi NPP data is worth checking against NOAA-20 or an
independent product.

\section*{Data and code availability}

Black Marble products are distributed by NASA's LAADS DAAC and require a free
Earthdata account. All code needed to reproduce the results, including the
R package \texttt{ntlpanel} \citep{ntlpanel}, the R scripts that extract the
regional series and the Python scripts that fit the calibration model and run
the analyses, is available at \url{https://github.com/iskakovs/ntlpanel}; the version used and
the replication scripts will be archived on Zenodo.

\section*{Use of generative AI}

The author independently developed the \texttt{ntlpanel} R package and the analysis scripts, conducted 
the analyses, and prepared the manuscript. Generative AI-assisted tools 
were used exclusively for minor language and editorial improvements. 
The author reviewed all content and takes full responsibility for the 
accuracy, originality, and integrity of the software and the publication.

\section*{Funding and competing interests}

This research received no specific funding. The author declares no competing interests.

\bibliographystyle{plainnat}
\bibliography{refs}

@article{roman2018,
  author  = {Rom{\'a}n, Miguel O. and Wang, Zhuosen and Sun, Qingsong and Kalb, Virginia and Miller, Steven D. and Molthan, Andrew and Schultz, Lori and Bell, Jordan and Stokes, Eleanor C. and Pandey, Bhartendu and Seto, Karen C. and Hall, Dorothy and others},
  title   = {{NASA}'s {Black Marble} nighttime lights product suite},
  journal = {Remote Sensing of Environment},
  year    = {2018},
  volume  = {210},
  pages   = {113--143},
  doi     = {10.1016/j.rse.2018.03.017}
}

@article{wang2021,
  author  = {Wang, Zhuosen and Rom{\'a}n, Miguel O. and Kalb, Virginia L. and Miller, Steven D. and Zhang, Jianglong and Shrestha, Ranjay M.},
  title   = {Quantifying uncertainties in nighttime light retrievals from {Suomi-NPP} and {NOAA-20} {VIIRS} {Day/Night Band} data},
  journal = {Remote Sensing of Environment},
  year    = {2021},
  volume  = {263},
  pages   = {112557},
  doi     = {10.1016/j.rse.2021.112557}
}

@article{cao2019,
  author  = {Cao, Changyong and Bai, Yan and Wang, Wenhui and Choi, Taeyoung},
  title   = {Radiometric inter-consistency of {VIIRS DNB} on {Suomi NPP} and {NOAA-20} from observations of reflected lunar lights over deep convective clouds},
  journal = {Remote Sensing},
  year    = {2019},
  volume  = {11},
  number  = {8},
  pages   = {934},
  doi     = {10.3390/rs11080934}
}

@article{henderson2012,
  author  = {Henderson, J. Vernon and Storeygard, Adam and Weil, David N.},
  title   = {Measuring economic growth from outer space},
  journal = {American Economic Review},
  year    = {2012},
  volume  = {102},
  number  = {2},
  pages   = {994--1028},
  doi     = {10.1257/aer.102.2.994}
}

@article{gibson2021which,
  author  = {Gibson, John and Olivia, Susan and Boe-Gibson, Geua and Li, Chao},
  title   = {Which night lights data should we use in economics, and where?},
  journal = {Journal of Development Economics},
  year    = {2021},
  volume  = {149},
  pages   = {102602},
  doi     = {10.1016/j.jdeveco.2020.102602}
}

@article{elvidge2017,
  author  = {Elvidge, Christopher D. and Baugh, Kimberly and Zhizhin, Mikhail and Hsu, Feng Chi and Ghosh, Tilottama},
  title   = {{VIIRS} night-time lights},
  journal = {International Journal of Remote Sensing},
  year    = {2017},
  volume  = {38},
  number  = {21},
  pages   = {5860--5879},
  doi     = {10.1080/01431161.2017.1342050}
}

@article{li2020,
  author  = {Li, Xuecao and Zhou, Yuyu and Zhao, Min and Zhao, Xia},
  title   = {A harmonized global nighttime light dataset 1992--2018},
  journal = {Scientific Data},
  year    = {2020},
  volume  = {7},
  pages   = {168},
  doi     = {10.1038/s41597-020-0510-y}
}

@article{donaldson2016,
  author  = {Donaldson, Dave and Storeygard, Adam},
  title   = {The view from above: Applications of satellite data in economics},
  journal = {Journal of Economic Perspectives},
  year    = {2016},
  volume  = {30},
  number  = {4},
  pages   = {171--198},
  doi     = {10.1257/jep.30.4.171}
}

@book{rubin1987,
  author    = {Rubin, Donald B.},
  title     = {Multiple Imputation for Nonresponse in Surveys},
  publisher = {Wiley},
  address   = {New York},
  year      = {1987},
  doi       = {10.1002/9780470316696}
}

@book{littlerubin2019,
  author    = {Little, Roderick J. A. and Rubin, Donald B.},
  title     = {Statistical Analysis with Missing Data},
  edition   = {Third},
  publisher = {Wiley},
  address   = {Hoboken, NJ},
  year      = {2019},
  doi       = {10.1002/9781119482260}
}

@book{gelmanhill2007,
  author    = {Gelman, Andrew and Hill, Jennifer},
  title     = {Data Analysis Using Regression and Multilevel/Hierarchical Models},
  publisher = {Cambridge University Press},
  address   = {Cambridge},
  year      = {2007},
  doi       = {10.1017/CBO9780511790942}
}

@article{roth2023,
  author  = {Roth, Jonathan and Sant'Anna, Pedro H. C. and Bilinski, Alyssa and Poe, John},
  title   = {What's trending in difference-in-differences? {A} synthesis of the recent econometrics literature},
  journal = {Journal of Econometrics},
  year    = {2023},
  volume  = {235},
  number  = {2},
  pages   = {2218--2244},
  doi     = {10.1016/j.jeconom.2023.03.008}
}

@misc{nesdis2026,
  author       = {{NOAA NESDIS}},
  title        = {Update \#4 -- {Cessation} of {Suomi National Polar-orbiting Partnership (S-NPP)} data to users on {November} 02, 2026 1540 {UTC} and decommissioning},
  howpublished = {Notice of changes, issued 2 November 2026},
  year         = {2026},
  url          = {https://www.nesdis.noaa.gov/news/update-4-cessation-of-suomi-national-polar-orbiting-partnership-s-npp-data-users-november-02-2026-1540-utc-and-decommissioning-issued-november-2-2026-1800-utc},
  note         = {Accessed 21 December 2026}
}

@misc{blackmarbler,
  author       = {Marty, Robert and Stefanini Vicente, Gabriel},
  title        = {{blackmarbler}: {Black Marble} Data and Statistics},
  howpublished = {R package, CRAN},
  year         = {2026},
  url          = {https://CRAN.R-project.org/package=blackmarbler},
  note         = {Version used to be recorded at the time of the cross-check}
}

@misc{ntlpanel,
  author       = {Iskakov, Serik},
  title        = {{ntlpanel}: Nighttime-light panels for econometrics},
  howpublished = {R package version 0.1.0.9000 (development version)},
  year         = {2026},
  url          = {https://github.com/iskakovs/ntlpanel}
}

@article{roman2024,
  author  = {Rom{\'a}n, Miguel O. and Justice, Chris and Paynter, Ian and Boucher, Peter B. and Devadiga, Sadashiva and Endsley, Arthur and others},
  title   = {Continuity between {NASA} {MODIS} Collection 6.1 and {VIIRS} Collection 2 land products},
  journal = {Remote Sensing of Environment},
  year    = {2024},
  volume  = {302},
  pages   = {113963},
  doi     = {10.1016/j.rse.2023.113963}
}

@article{chen2021,
  author  = {Chen, Hongda and Sun, Chengbo and Xiong, Xiaoxiong and Sarid, Gal and Sun, Junqiang},
  title   = {{SNPP} {VIIRS} Day Night Band: Ten Years of On-Orbit Calibration and Performance},
  journal = {Remote Sensing},
  year    = {2021},
  volume  = {13},
  number  = {20},
  pages   = {4179},
  doi     = {10.3390/rs13204179}
}

@misc{ospo2021iam,
  author       = {{NOAA Office of Satellite and Product Operations}},
  title        = {{NPP} Inclination Adjustment Maneuver ({IAM}) scheduled for {November} 18, 2021},
  howpublished = {ESPC notification, issued 18 November 2021},
  year         = {2021},
  url          = {https://ospo.noaa.gov/data/messages/2021/11/MSG_20211118_1624.html}
}

@misc{ospo2024iam,
  author       = {{NOAA Office of Satellite and Product Operations}},
  title        = {{S-NPP} Inclination Adjustment Maneuver ({IAM}) scheduled for {March} 06, 2024},
  howpublished = {ESPC notification, issued 4 March 2024},
  year         = {2024},
  url          = {https://ospo.noaa.gov/data/messages/2024/03/MSG_20240304_2036.html}
}

@misc{ospo2022viirs,
  author       = {{NOAA Office of Satellite and Product Operations}},
  title        = {{S-NPP} {VIIRS} instrument issue during Rev 55272, update \#3},
  howpublished = {ESPC notification, issued 7 July 2022},
  year         = {2022},
  url          = {https://ospo.noaa.gov/data/messages/2022/07/MSG_20220707_2318.html}
}

@misc{earthdata2022safemode,
  author       = {{NASA Earthdata}},
  title        = {{Suomi NPP} recovers from safe mode},
  howpublished = {Data alert, issued 26 July 2022, resolved 20 August 2022},
  year         = {2022},
  url          = {https://www.earthdata.nasa.gov/data/alerts-outages/suomi-npp-recovers-from-safe-mode}
}

@article{pymc2023,
  author  = {Abril-Pla, Oriol and Andreani, Virgile and Carroll, Colin and Dong, Larry and Fonnesbeck, Christopher J. and Kochurov, Maxim and Kumar, Ravin and Lao, Junpeng and others},
  title   = {{PyMC}: a modern, and comprehensive probabilistic programming framework in {Python}},
  journal = {PeerJ Computer Science},
  year    = {2023},
  volume  = {9},
  pages   = {e1516},
  doi     = {10.7717/peerj-cs.1516}
}

@inproceedings{statsmodels2010,
  author    = {Seabold, Skipper and Perktold, Josef},
  title     = {Statsmodels: Econometric and statistical modeling with {Python}},
  booktitle = {Proceedings of the 9th Python in Science Conference},
  year      = {2010},
  pages     = {92--96},
  doi       = {10.25080/Majora-92bf1922-011}
}

@article{cheng2026,
  author  = {Cheng, Hongquan and Geng, Mengqing and Li, Xuecao and Li, Shijie and Zhao, Min and Lin, Chen and others},
  title   = {A temporally consistent global 500\,m-resolution monthly {VIIRS}-like nighttime light dataset (1992--2024)},
  journal = {Earth System Science Data},
  year    = {2026},
  volume  = {18},
  number  = {5},
  pages   = {3449--3479},
  doi     = {10.5194/essd-18-3449-2026}
}

@misc{laadsvj146a2,
  author       = {{NASA LAADS DAAC}},
  title        = {{VJ146A2} -- {VIIRS/JPSS1} Gap-Filled Lunar {BRDF}-Adjusted Nighttime Lights Daily {L3} Global 15 arc-second Linear Lat Lon Grid},
  howpublished = {Product page},
  year         = {2026},
  url          = {https://ladsweb.modaps.eosdis.nasa.gov/missions-and-measurements/products/VJ146A2},
  note         = {Accessed 22 December 2026}
}

@misc{earthdata2026transition,
  author       = {{NASA Earthdata}},
  title        = {{Suomi NPP} data announcement},
  howpublished = {Notice on Earthdata pages},
  year         = {2026},
  url          = {https://earthdata.nasa.gov/news/worldview-image-archive/bangkok-thailand-night},
  note         = {Accessed 22 December 2026}
}

@misc{ebrd2023,
  author       = {{European Bank for Reconstruction and Development}},
  title        = {{EBRD} helps {Ust-Kamenogorsk} complete street lighting upgrade},
  howpublished = {News release},
  year         = {2023},
  url          = {https://www.ebrd.com/home/news-and-events/news/2023/ebrd-helps-ustkamenogorsk-complete-street-lighting-upgrade.html}
}

@misc{envfinance2021,
  author       = {{Environmental Finance}},
  title        = {Investment of the year, energy: {Atyrau} street lighting by {EDB}},
  howpublished = {Impact Awards 2021},
  year         = {2021},
  url          = {https://www.environmental-finance.com/content/awards/impact-awards-2021/winners/impact-project/investment-of-the-year-energy-atyrau-street-lighting-by-edb.html}
}

@misc{bns2021gdp,
  author       = {{Bureau of National Statistics of the Republic of Kazakhstan}},
  title        = {Gross Domestic Product (brochure with gross regional product by region, 2016--2020)},
  year         = {2021},
  url          = {https://stat.gov.kz/upload/medialibrary/2aa/7eudbiqxcs88wy21eugy2k06zwpnk6uo/\%D0\%92\%D0\%92\%D0\%9F\%202021\%20\%D0\%B0\%D0\%BD\%D0\%B3.pdf}
}

@misc{bns2023grp,
  author       = {{Bureau of National Statistics of the Republic of Kazakhstan}},
  title        = {Gross Regional Product of the {Republic of Kazakhstan} for 2022 with the Allocation of the Non-Observed Economy},
  howpublished = {Statistical release, published 23 August},
  year         = {2023},
  url          = {https://stat.gov.kz/upload/iblock/2a9/hznkmz9m5tklc8ry1254unnhg3tt8s9d/\%D0\%91-01-09-\%D0\%93\%20(\%D0\%B0\%D0\%BD\%D0\%B3\%D0\%BB).pdf}
}

@misc{bns2024grp,
  author       = {{Bureau of National Statistics of the Republic of Kazakhstan}},
  title        = {Gross Regional Product of the {Republic of Kazakhstan} for 2023 with the Allocation of the Unobserved Economy},
  howpublished = {Statistical release, published 23 August},
  year         = {2024},
  url          = {https://stat.gov.kz/api/iblock/element/208072/file/en/}
}

@misc{bns2025grp,
  author       = {{Bureau of National Statistics of the Republic of Kazakhstan}},
  title        = {Gross Regional Product of the {Republic of Kazakhstan} for 2024 with the Allocation of the Non-Observed Economy},
  howpublished = {Statistical release (in Russian), published 22 August},
  year         = {2025},
  url          = {https://stat.gov.kz/api/iblock/element/335563/file/ru/}
}

@misc{bns2026grp,
  author       = {{Bureau of National Statistics of the Republic of Kazakhstan}},
  title        = {Gross Regional Product of the {Republic of Kazakhstan} for 2025 with the Allocation of the Non-Observed Economy},
  howpublished = {Statistical release (in Russian), published 24 August},
  year         = {2026},
  url          = {https://stat.gov.kz/api/iblock/element/335565/file/ru/}
}

@article{elvidge2021,
  author  = {Elvidge, Christopher D. and Zhizhin, Mikhail and Ghosh, Tilottama and Hsu, Feng-Chi and Taneja, Jay},
  title   = {Annual Time Series of Global {VIIRS} Nighttime Lights Derived from Monthly Averages: 2012 to 2019},
  journal = {Remote Sensing},
  year    = {2021},
  volume  = {13},
  number  = {5},
  pages   = {922},
  doi     = {10.3390/rs13050922}
}

@misc{zhizhin2026flares,
  author       = {Zhizhin, M. and Ghosh, T. and Gleason, G. and Elvidge, C. D. and Bazilian, M.},
  title        = {{VIIRS} Nightfire Upstream Gas-Flaring Volumes, 2012--2025: Annual Site, Country and Global Records and Monthly Series ({MYC25Q4}), Version 1.0},
  howpublished = {Data set, Zenodo},
  year         = {2026},
  doi          = {10.5281/zenodo.23091822}
}

\end{document}